\documentclass[11pt,a4paper]{article}
\usepackage[T1]{fontenc}
\usepackage[utf8]{inputenc}
\usepackage{lmodern,microtype}
\usepackage{amsmath,amssymb,amsthm,mathtools}
\usepackage{geometry,xcolor,hyperref,needspace}
\hypersetup{colorlinks=true,linkcolor=black,citecolor=black,urlcolor=black}
\newtheorem{proposition}{Proposition}
\newtheorem{lemma}{Lemma}
\newcommand{\TV}{d_{\mathrm{TV}}}
\newcommand{\E}{\mathbb E}
\newcommand{\F}{\mathbb F}
\newcommand{\poly}{\mathrm{poly}}
\usepackage{array}
\newcolumntype{R}[1]{>{\raggedright\arraybackslash}p{#1}}
\makeatletter
\renewcommand\paragraph{\@startsection{paragraph}{4}{\z@}{2.0ex \@plus .5ex \@minus .2ex}{-1em}{\normalfont\normalsize\itshape}}
\makeatother
\title{\bfseries On Benchmarking Quantum Algorithms\\Without Quantum Computers}
\author{Vedran Dunjko\\\small aQa, Leiden University}
\date{November 2026}
\begin{document}
\maketitle
\begin{abstract}
Can one benchmark a quantum algorithm at scale without a large quantum computer? Intuitively there is a tension: to test an algorithm in every respect one must know what it outputs, so benchmarking without limits on a classical computer would amount to simulating the computation. Yet for several algorithms proposed as candidates for quantum advantage, and hence believed not to be classically simulable, interesting quantities are classically accessible, that is, computable without a quantum computer, and from them task-relevant benchmarks follow. Examples are the mean solution quality in decoded quantum interferometry, score moments in shallow QAOA, and parity moments of classically trained, quantum-deployed generative models. In this note we investigate this tension. We ask how informative classically accessible quantities can be before computing them becomes as hard as replacing the quantum algorithm classically, using heuristics for optimization and generative modeling as examples. We first survey which performance-informative quantities, for example various application scores and diversity measures in generative modeling, and success probabilities in optimization, can be computed from the classically accessible quantities. We then elaborate how a true tension arises only for much stronger information than these benchmarks need: approximate expectation values, even of very broad classes of tests, do not by themselves yield a classical sampler, whereas conditional information, known Fourier support or the circuit description sometimes do. For optimization, where a replacement need only find comparably good solutions, partial conditional information already suffices. This note draws chiefly on established results and a few direct consequences; it does not settle the usefulness or hardness of particular trained models.
\end{abstract}

\section*{Preface}

The milestone results on decoded quantum interferometry~\cite{jordan2025} and classically trained, quantum-deployed generative modeling~\cite{recio2025} inspired me to, over the last year and a half, think increasingly about the potential and limitations of benchmarking heuristic quantum algorithms without quantum computers. I have mentioned these ideas in talks, adding observations from one talk to another, and was often asked to write down the details. What began as a short summary designed to share by email gradually became this longer note.

I regarded the material as reflections on a research question rather than a conventional research paper, and found it difficult to justify the time that a substantial manuscript would require. I therefore made a bargain with myself: I would write it up while exploring how much time AI tools could save in extended scientific writing, which I am late to adopt. The result is this note, which is longer and more technical than I originally intended. Thus I used OpenAI and Anthropic models (Opus 5.5 and Astra 6 on Medium mostly, but at times Fable 5.1 and Astra 6 on high) extensively. One part was organizing the text based on my chaotic but quite extensive notes. The other was distilling cleaner theorems and proofs. Especially for the latter, for transparency, I give a very detailed explanation of what was done by the models and what input I gave them in the Disclaimer on AI use before the Appendices. 

\section{Introduction}\label{sec:intro}
Will a quantum algorithm outperform classical algorithms on a problem we actually care about? For exact and approximation algorithms, complexity-theoretic guarantees and resource counting can provide part of the answer. Yet precise quantitative predictions may require difficult, prefactor-sensitive analyses, while worst-case (and even average-case) bounds need not settle performance on particular instances of relevance. For heuristic approaches, including much of optimization and machine learning, we must, even more so, measure performance on specific problems, input distributions, or datasets to understand which method is better.

This is awkward if the interesting regime lies beyond available quantum hardware, which is still the norm. This is typically addressed by either sacrificing size of simulation, or by relying on classical proxy or surrogate models. Simulating toy instances and extrapolating can help, but small systems may miss behaviors that appear only at larger scales. This is, e.g., particularly true in AI, where performance of classical neural networks also depends strongly on model and data scale~\cite{kaplan2020,hoffmann2022}. Classical proxy or surrogate models, including tensor networks, allow for valuable analyses but raise their own questions about extrapolation\footnote{Consider, for example, an inexact MPS simulation of a quantum model. If we study the simulation at a fixed bond dimension, both success and failure to perform better than some benchmark of relevance are problematic; the former (if achieved at comparable cost) implies that a truly quantum simulation is not necessary \emph{for that benchmark} --- which may be useful in general, but not good if we are interested in quantum advantages relative to that benchmark, whereas the latter is either bad news or not informative (we may simply have a bad proxy model). This can be mitigated by controlling the `faithfulness' of the proxy model, e.g., by controlling the bond dimension with the goal of extrapolating the true quantum performance value, but this then requires an assumption that such an extrapolation can be made reliably, which in general may be unjustified.} and the faithfulness of the surrogate.

{\color{black} There is another possibility: for some quantum algorithms we can compute a \emph{benchmark of the intended large quantum algorithm} without running it or producing its outputs directly.}

{\color{black} Two recent developments are particularly interesting in this respect. In decoded quantum interferometry (DQI), for certain structured optimization problems and under ideal decoding assumptions, we can compute the expected quality of the solutions the quantum algorithm will produce without needing to find any such solution~\cite{jordan2025}. Similarly, for classically trained, quantum-deployed IQP circuit Born machines, we can estimate certain properties of the output distribution (parity moments) without sampling the model~\cite{recio2025,vandenNest2010}. As we discuss in Sec.~\ref{sec:bench}, we can use these to compute not just the training loss, but also some scores and diversity measures of relevance to the application. It would be very useful to have more examples of this kind.}

{\color{black} The question I want to address in this note is whether there are fundamental reasons why we should \emph{not} be able to execute a truly meaningful benchmark of a quantum heuristic method that actually offers a quantum advantage, without a quantum computer. We approach this question by asking \textit{when classical benchmarkability implies classical reproducibility}: if the ability to compute certain benchmarks (or the quantities used to compute them), together with the description of the quantum method, suffices to reproduce its relevant capabilities classically, then these benchmarks cannot be efficiently accessible for a method with the corresponding quantum advantage. Of course, what we mean by a `classical reproduction', and at what cost, depends on the task, and what the properties of the benchmark estimated are. Note that the model-side quantities entering a benchmark are themselves computed from the model description and so add no information to it; the question is whether whatever makes them efficiently computable also makes the outputs efficiently producible.}

A useful benchmark must be connected to what one actually cares about---call this the \emph{gold-standard performance objective}, and in many settings we may be dealing with more than one. For optimization tasks, the objective function itself is usually available, and it forms the gold standard, and so the links can be made rather precisely. For generative modeling, any gold standard is in practice often much less clear. We thus keep \textit{three layers} apart: (1) \textit{properties} of the algorithm's outputs that we can compute classically, such as parity moments or a mean solution quality; (2) \textit{benchmarks}, the task-relevant scores computed from such properties; and (3) the \textit{gold standard}. Two gaps separate them. Not every benchmark can be computed from the accessible properties, and a benchmark can look meaningful and still fail to capture the gold standard. The training loss of a generative model is, in this picture, one more benchmark: the one the model was fitted to.

{\color{black} There are two possible concerns here, which are rather different. Concern 1 is very important from a practical perspective: it may be possible to match or beat the quantum method on the benchmarks we have chosen, for instance by finding a classical algorithm which optimizes the benchmarks themselves, without learning anything about how to reproduce the quantum outputs. What kind of `bad news' this is can differ. If the benchmarked property which can be classically optimized  is truly intimately related to the task, e.g. in the case of the cost function in optimization, then indeed no quantum advantage is possible. However  if they are only proxies for the task we actually care about (see later discussions on generative modelling), it need not be bad news for the quantum method and there may be true value in assessing those benchmarks while still keeping a possibility for a quantum advantage. Concern 2 is from a quantum information perspective the more interesting, and is the main subject of this note.  It pertains to the possibility that the  very ability to compute the benchmarks might give us a way of reproducing the quantum method's relevant capabilities, even on properties we did not set out to benchmark.}

In terms of the three layers, Concern 1 is about benchmarks: it is the more serious, the closer the benchmark is to the gold standard. Concern 2 is about properties: are some classically computable properties so informative that computing them already yields a classical replacement, whatever the gold standard? We will see that conditional information is of this kind, whereas the global expectation values from which our benchmarks are computed are not, at least not by themselves.

\Needspace{6\baselineskip}{\color{black}  In understanding these two obstacles to a classically benchmarked quantum advantage, it is useful to discuss three aspects of the problem: }

\begin{itemize}\setlength{\itemsep}{0pt}\setlength{\topsep}{3pt}
\item \emph{Benchmarkability:} which properties of the \emph{actual} intended quantum algorithm can be estimated without running it?
\item \emph{Usefulness:} what do these estimates establish about performance on the chosen task?
\item \emph{Classical reproducibility:} when does this information also allow a classical algorithm to perform the corresponding task, under an appropriate reproduction criterion?
\end{itemize}
The first two aspects correspond to the two gaps; the third asks what follows from classical access at each layer.

What it should mean to replace the quantum method classically depends on the gap between benchmark and gold standard. In optimization the gold standard is known, so a benchmark can be related to the goal directly and may coincide with it. In generative modeling this may not be the case: a classical method could agree with the quantum model on every benchmark we announce and still lack properties we care about but did not test. The safe demand is then that the classical sampler be close to the model's output distribution in total variation, since this preserves the expectation of every bounded test, announced or not. Section~\ref{sec:setting} makes both notions precise. Section~\ref{sec:setting} fixes the vocabulary: what we mean by a benchmark, and what it means to reproduce a quantum algorithm classically in each of the two applications. Section~\ref{sec:bench} addresses the first two aspects through examples, and Section~\ref{sec:repro} the third.

\subsection*{Scope and technical contributions}
There is an ongoing debate about various types of dequantization, and about the hardness, of some of the models we will mention. This debate is not the central topic of this note, but aspects of it are covered in Ref.~\cite{kurkinmoltenidunjko2026}, which is a parallel paper providing more techincal findings. Here we study the more abstract question of the relationship between classical benchmarking and quantum advantage, using these algorithms as case studies.

For concreteness, the more technical observations of this note are summarized here. Most are direct applications or elementary extensions of existing results; the statements are collected to expose the relevant distinctions, not to claim substantial algorithmic advances. 
\begin{itemize}\setlength{\itemsep}{2pt}\setlength{\topsep}{3pt}

\item \emph{Framework and terminology.} We separate the classically computable properties of a quantum algorithm's outputs, the benchmarks computed from them, and the gold standard those benchmarks stand for, and we distinguish three ways in which a classical algorithm can stand in for a quantum one: spoofing its benchmarks, dequantizing the task, and simulating the output distribution (Sec.~\ref{sec:setting}).
\item \emph{Generative benchmarks.} From existing parity-moment estimators we obtain application-defined scores (Proposition~\ref{prop:benchmark}), including decision trees and fixed-depth polynomial-activation networks (Proposition~\ref{prop:tree} and Lemma~\ref{lem:poly-network}), and collision-based diversity measures (Proposition~\ref{prop:collision}); the training loss is the first instance. These follow from standard Fourier identities and estimation arguments.
{\color{black} We also discuss other classically trainable generative models and point to existing observable-estimation methods for shallow circuits and suitable dynamical Lie algebras~\cite{bravyigossetmovassagh2021,goh2025} as further sources of benchmarks.}

\item \emph{Optimization benchmarks.} Known DQI performance formulas yield finite-size bounds on the probability of finding solutions above a score threshold. For bounded-degree, fixed-depth QAOA, local causal cones make fixed-order score moments accessible, giving elementary tail bounds on the natural fluctuation scale (Proposition~\ref{prop:qaoamoments}). Predicting a score is distinct from producing a witness.
\item \emph{Limits and sufficient conditions for reproduction.} Small-bias and statistical-query examples show that accurate global expectations need not identify a distribution in TV. Conversely, prefix conditionals, a known polynomial-size Fourier support (Proposition~\ref{prop:sampler}) or, in a Clifford IQP example, the circuit description give a sampler, and very strongly noised shallow-circuit outputs can be sampled (Proposition~\ref{prop:smoothed}). For optimization, partial conditional information already gives a dominating sampler, which preserves efficient solution finding without reproducing the distribution. These are mainly elementary reductions or consequences of prior work, and do not establish efficient classical replacements for the DQI or trained generative models considered.

\end{itemize}

\section{Setting: benchmarks, tasks and classical reproduction}\label{sec:setting}
This section fixes the terminology. We explain what we mean by a benchmark (Sec.~\ref{sec:setting-bench}), what the gold standard is in each of the two applications (Sec.~\ref{sec:setting-tasks}), in which senses a classical algorithm can stand in for a quantum one (Sec.~\ref{sec:setting-levels}), and what that classical algorithm is given (Sec.~\ref{sec:setting-access}).

\subsection{Benchmarks}\label{sec:setting-bench}
{\color{black} The word \emph{benchmark} has many meanings. In this note, we mean \textit{a task-relevant performance indicator}\footnote{In other words, a benchmark allows us to compare the quality of two methods on the same input.}; for simplicity, think of a real-valued score, with larger values better. We acknowledge that in some literature terms like ``metric'' or ``figure of merit'' may be preferred for the concept we are aiming to capture, but we stick with the term benchmark as it enables benchmarking. To be more precise, for an algorithm $A$ taking an instance $x$ and producing a possibly random output $z$ (think of an approximate optimum of a function, or a sample from a target distribution), let $f_x(z)\in[0,1]$ be a \emph{quality function}, specified by the task independently of $A$. A natural performance measure is}

\begin{equation}\label{eq:averages}
 b_A(x)=\E_{z\sim A(x)}f_x(z),
\end{equation}

{\color{black} which averages the quality of outputs of one algorithm on a fixed instance. For an already-trained generative model\footnote{So without an external instance. In general we can take $x$ to mean a dataset in which case $A(x)$ would mean the model trained on the dataset $x$ assuming all other hyperparameters are fixed.}  let $q$ denote its output distribution; we write $\E_{z\sim q}g(z)$ for the expected score. We may also regard a fixed number of independent executions of $A$ as a single algorithm with tuple-valued output. Thus, the formulation in Eq.~\eqref{eq:averages} also encompasses benchmarks based on pairs or larger collections of samples, such as collision probabilities and pairwise diversity measures; see Proposition~\ref{prop:collision}. In another generalization, one can consider $\overline b_A(D)=\E_{x\sim D}b_A(x)$ which also averages over a chosen input distribution $D$. We focus on the instance-specific quantities in this note; instance-averaged performance raises further interesting questions but is not pursued here.}

We use the word for the quality of an algorithm on a task, not for the fidelity of a device, as in randomized or cross-entropy benchmarking.

{\color{black} Classically accessible output statistics, such as parity moments, need not themselves be meaningful performance indicators, but they can be used to calculate benchmarks, as we discuss later in particular in the context of generative modelling, such as expected quality, maximum mean discrepancy (MMD relative to a dataset)\footnote{Note that the squared MMD can also be written as a weighted average, over parities, of the squared difference between the parity moments of the model and those of the dataset; see Sec.~\ref{sec:bench-gen} and Refs.~\cite{recio2025,shen2026}.}, and collision statistics. Of course other measures exist; however, this one is related to quantities we can compute for the concrete algorithms we will be investigating, and more generally is more informative than it may seem at first glance.}\footnote{Any quality notion that depends only on the outputs of a (randomized) algorithm or model is in the most general case a functional of its output distribution (in the case of optimization, conditioned on the instance, and in the case of a generative model, on the trained model). Deterministic algorithms simply correspond to point masses. An expectation $q\mapsto\E_qg$ is linear \emph{in the distribution $q$}, which may seem restrictive. But sufficiently rich finite collections of expectations $\{\E_qg_j\}_j$ can in principle capture an entire distribution on a finite output space, as in characteristic-kernel mean embeddings underlying maximum mean discrepancy~\cite{gretton2012}. We do point out that this concerns sufficiently rich collections of \emph{exact} expectations; the number of expectations needed may be exponential, and the finite precision of accessible moments generally prevents identifying an arbitrary law in total variation, as discussed in Sec.~\ref{sec:repro-fourier}.}

\subsection{Generative modeling, optimization and their gold standards}\label{sec:setting-tasks}
For \emph{generative models}, even defining the goal is often difficult. {We use \emph{molecular generation for drug discovery} as a running example: a generator proposes candidate molecules, and computational predictors estimate pharmacologically relevant properties such as toxicity and absorption~\cite{ekins2024}.} But useful molecules must satisfy many further requirements---including synthesizability, novelty, interactions with other drugs and properties that may become important only later. This is a general difficulty of real world applications of generative learning, not a peculiarity of quantum models.
A computational predictor of molecular properties, for example, may only be a proxy for the desired application, whereas the actual value can only be assessed much further down the line in an industrial process.

We therefore distinguish the \emph{training loss}, additional \emph{proxy benchmarks} used to evaluate the resulting model, and the only partly specified \emph{application goal}. Goodhart's-law concerns~\cite{goodhart1975} arise when a proxy becomes a target in its own right: maximizing an average predicted molecular property might simply reward repeatedly outputting one high-scoring molecule. Evaluating models on other, preferably held-out, benchmarks can test behavior not directly optimized during training, but does not turn those benchmarks into the ultimate goal.

Optimization provides a simpler gold standard: $x$ specifies the optimization problem, $z$ is a candidate solution, and $f_x(z)$ is its known objective. A sampling optimizer $A(x)$ returns a random candidate $z$. Alongside the mean $b_A(x)=\E_{z\sim A(x)}f_x(z)$, a directly operational benchmark is the \emph{threshold-success probability}
\[
 p_A(x,t)=\Pr_{z\sim A(x)}[f_x(z)\ge t].
\]
If $p_A(x,t)\ge1/\poly(n)$, polynomially many independent executions find a solution reaching $t$ with high probability. Thus, for a chosen inverse-polynomial repetition-scale $\gamma$, the relevant score is the \emph{attainable threshold}
\[
 T_{A,\gamma}(x)=\max\{t:\Pr_{z\sim A(x)}[f_x(z)\ge t]\ge\gamma\}.
\]
This is a maximum \emph{quality threshold whose total event probability} is at least $\gamma$, not the maximum over individual strings each appearing with probability $\gamma$: every good string may have exponentially small probability. A classical optimizer finding a comparably good solution at comparable cost matches this capability even if its output law is far from $A(x)$ in TV.
Section~\ref{sec:setting-levels} also gives an objective-independent sufficient condition that preserves all such non-negligible success events.

In either setting, we must distinguish what a benchmark tells us about the algorithm's functionalities from whether those functionalities are useful for the intended task.

\subsection{Spoofing, dequantization and simulation}\label{sec:setting-levels}
The notion of classical reproduction depends on what we ask the algorithm to do. A classical algorithm can stand in for a quantum one in three senses, summarized in Table~\ref{tab:levels}. Simulation implies the other two, up to the simulation error. Spoofing and dequantization are incomparable in general: matching the announced benchmarks need not solve the task, and solving the task need not match a benchmark, which can be harder to match than the task is to solve.

\begin{table}[ht]
\centering\small
\begin{tabular}{@{}R{2.4cm}R{4.3cm}R{4.5cm}R{3.1cm}@{}}
\hline
Notion & The classical algorithm must & What is then guaranteed & Role in this note\\
\hline
Spoofing & match the announced benchmarks & nothing beyond those benchmarks & Concern 1 (cf.~\cite{kurkinmoltenidunjko2026})\\
Dequantization & match the task's own quality criterion & the task, but not other properties of the outputs & optimization\\
Simulation & match the output law in total variation & every bounded test, announced or not & generative models\\
\hline
\end{tabular}
\caption{Three senses in which a classical algorithm can stand in for a quantum one. They do not form a strict hierarchy: simulation (approximately) implies the other two, but spoofing and dequantization are incomparable in general, since a benchmark can be harder to match than the task is to solve.}
\label{tab:levels}
\end{table}

\paragraph{Spoofing.}
We say that a classical algorithm \emph{spoofs} a set of benchmarks of a quantum model if it matches or exceeds, up to a small tolerance, the model's value on each of them; nothing is implied about other properties. This is the sense in which the word is used for statistical tests of quantum sampling experiments, where passing the test is likewise distinct from sampling correctly~\cite{aaronsongunn2020}.
There are two distinct ways to construct classical competitors on specified benchmarks. {\color{black} One is \emph{benchmark optimization}: trying to find an optimal (or approximately optimal) classical sampler by inspecting the benchmark itself, without using information about the particular quantum model.} For a single expected-quality score on unrestricted outputs, for example,  this amounts to finding a highest-scoring output and repeatedly producing it. {\color{black} The other is \emph{model-informed benchmark spoofing}:} using the quantum model's description or accessible properties to construct a classical algorithm that matches or surpasses its performance on the specified benchmarks, without necessarily optimizing them (classical samplers built to match the low-order marginals of Gaussian boson sampling experiments are a precedent~\cite{villalonga2021}). {\color{black} Both, if successful in matching or exceeding the quantum benchmark values, achieve spoofing of those benchmarks.} The second approach may appear more likely to preserve other properties of the quantum model, since it exploits information about that model. However, agreement on the specified benchmarks generally does not guarantee agreement on other properties, let alone closeness of the output distributions in total variation. Neither approach therefore necessarily reproduces the model's usefulness for the broader application.

\paragraph{Dequantization.}
In the literature, dequantization may mean a classical algorithm matching a quantum one on specified tasks, sometimes across a suite of learning tasks~\cite{tang2019,gilfuster2025}, or classical surrogation of a quantum model family~\cite{shin2024}. These are distinct from simulating a fixed model's output distribution.
We use the word in the task-level sense: a quantum algorithm for a task with a specified quality criterion is \emph{dequantized} if a classical algorithm with the same inputs reaches comparable quality at polynomially related cost, with no requirement that its outputs resemble those of the quantum algorithm.
For \emph{optimization}, the quality of an individual solution is usually given by the objective itself. Reproducing an optimizer's capability therefore means \emph{finding comparably good solutions at comparable cost}, not imitating its output distribution. A classically predicted mean, score moments or instance-averaged quality need not give a way to find such solutions. Our DQI and QAOA examples illustrate this distinction; the longer discussion is again in Appendix~\ref{app:scope}. {The dominating samplers defined below give an objective-independent sufficient condition for reproducing optimization success without reproducing the full output distribution.}

\paragraph{Simulation.}
For generative models we study a deliberately stronger reproduction criterion instead: \emph{simulation} of the trained model, more precisely $\varepsilon$-simulation in the sense of Ref.~\cite{pashayan2020}, in which an efficient classical sampler reproduces the fixed trained quantum output law $q$ to small total-variation (TV) distance,
\begin{equation}\label{eq:tv}
 \TV(p,q)=\frac12\sum_z|p(z)-q(z)|.
\end{equation}
(In Ref.~\cite{gilfuster2025} ``simulation'' refers to evaluating the function computed by a model; sampling from the output law is its analogue for a generator.)

If $\TV(p,q)\le\varepsilon$, then $|\E_pg-\E_qg|\le\varepsilon$ for \emph{every} bounded score $g:\{0,1\}^n\to[0,1]$, including properties that we may decide to test at a later stage. This provides a reason to study TV beyond sampling-hardness conventions: {\color{black} it preserves the expectations of bounded output-based tests, \emph{if those tests capture useful properties}. For tests of several independent outputs the corresponding error grows at most linearly in the number of outputs (Appendix~\ref{app:scope}).} For example, certain models may have the right inductive bias for a task by construction, and have desirable properties guaranteed if some connected benchmark quality is met.\footnote{Arguably, some such assumption should hold for generative modeling to make sense. After all, the models are trained to match empirical distributions of the dataset, which in turn will typically be very far from the ground truth.} We do not assume that a quantum architecture has a beneficial inductive bias; that must be argued separately for each setting. However, if the trained model can be efficiently simulated classically to the precision required by the application, then it cannot offer a superpolynomial advantage in the generation of those outputs. TV closeness is sufficient, not necessary, for equal application value. We leave the distinct and potentially rich problem of spoofing to companion work \cite{kurkinmoltenidunjko2026} and expand on the alternatives in Appendix~\ref{app:scope}.

\paragraph{Which notion for which task.}
Which notion is appropriate depends on the task. In optimization the task's own criterion is known and can itself serve as a benchmark, so dequantization is the natural demand. For generative modeling we take the progressive\footnote{I.e.\ more open to quantum utility.} view. We consider settings where there is a priori no clear criterion to fully fix what it means to dequantize, and where the spoofing of the announced benchmarks is not sufficient. This is what motivates us to study simulation as a deliberately strong, task-independent criterion. Certain types of property spoofing, i.e.\ moment matching, are discussed in detail in Ref.~\cite{kurkinmoltenidunjko2026}.

\paragraph{For optimization: an objective-independent sufficient criterion.}
{\color{black} Call an efficiently classically samplable distribution $r_x$ a \emph{$(\kappa,\varepsilon)$-dominating sampler} of $q_x$ if, for a polynomially bounded $\kappa(n)\ge1$ independent of the instance and event, and $\varepsilon\ge0$,
\begin{equation}\label{eq:event-spoof}
  q_x(E)\le \kappa(n) r_x(E)+\varepsilon
  \qquad\text{for every event }E\subseteq\{0,1\}^n.
\end{equation}
The case $\kappa=1$ is exactly TV distance at most $\varepsilon$ (apply the inequality also to complements). For $\varepsilon=0$ this reduces to pointwise domination $q_x(z)\le\kappa(n)r_x(z)$, by applying the inequality to singletons and summing. We call this special case a $\kappa$-dominating sampler. For any objective $f_x$ and threshold $t$, if the quantum optimizer reaches the good-solution set $S_{x,t}=\{z:f_x(z)\ge t\}$ with probability at least $\gamma>\varepsilon$, then the classical sampler reaches it with probability at least $(\gamma-\varepsilon)/\kappa(n)$. In particular,
\[
 T_{r,(\gamma-\varepsilon)/\kappa}(x)\ge T_{q,\gamma}(x).
\]
If $\gamma\ge1/\poly(n)$ and $\varepsilon\le\gamma/2$, this preserves polynomial-time findability, with at most a factor $2\kappa(n)$ in the repetition scale, provided sampling $r_x$ is efficient. This is not a guarantee of practical competitiveness or of eliminating polynomial speedups. No individual good string need have inverse-polynomial probability.}
We use this criterion mainly for optimization. A polynomial $\kappa$ suffices to dequantize optimization under any objective, because success there is a single event whose probability repetition amplifies. It does not preserve mean scores or diversity, so it is insufficient for the distributional reproduction we ask of generative models, although it can be relevant to generative tasks concerned with finding particular desirable outputs. The case $\kappa=1$ is $\varepsilon$-simulation.\footnote{In simulation terms, the case $\varepsilon=0$ is the one-sided half of weak simulation with multiplicative error~\cite{bremnerjozashepherd2011}, here with polynomial rather than constant error. The quantity $\max_E[q_x(E)-\kappa r_x(E)]$ is the hockey-stick divergence $E_\kappa(q_x\|r_x)$~\cite{sasonverdu2016}, so Eq.~\eqref{eq:event-spoof} reads $E_\kappa(q_x\|r_x)\le\varepsilon$. This has the same form as approximate differential privacy, where however $\varepsilon$ conventionally denotes the logarithm of our $\kappa$.}

\subsection{Inputs to the classical algorithm in this note}\label{sec:setting-access}
In this note, for the generative learning case, we consider classical reproduction of a \emph{fixed trained model}, without giving the classical sampler the original training set. The classical competitor may use the model's circuit description and trained classical parameters; using these does not require a quantum computer. Granting samples generated by the quantum device would instead presuppose access to the device we aim to do without. The exclusion of the original data is also deliberate: we seek to isolate reproduction of the fixed output law from model information, rather than allow a separate data-driven learning or benchmark-matching strategy. Access to training data, or to samples from the trained generator itself, can make certain spoofing tasks easier and can change the assumptions underlying hardness arguments; these distinctions are discussed further in Ref.~\cite{kurkinmoltenidunjko2026}.\footnote{In many cases data does not change the picture. Ref.~\cite{kurkinmoltenidunjko2026} shows that an amount of data that is constant, that is, independent of the required precision, does not help in spoofing parity moments to arbitrary precision. Since a sampler that is close in TV also matches all parity moments, the same then holds for TV-close sampling to arbitrary precision.} Crucially, the trained output distribution need not coincide with the empirical data distribution. The trained model may exhibit properties or an inductive bias not evident from the finite dataset, so reproducing the data need not reproduce the model.\footnote{A target law may be far in TV from the empirical distribution, even when generative modeling succeeds.} Here we therefore ask what a classical algorithm can reproduce from the trained model and the classical expectation-estimation tools under consideration, without additionally granting access to the training set or an oracle supplying samples from the model.
In the terminology of Ref.~\cite{cerezo2025}, we thus consider purely classical reproduction, with no initial phase in which data is collected from a quantum device.

Two further conventions apply throughout. A polynomial-time reduction can rule out a superpolynomial separation in the specified access model, but need not rule out polynomial or practical speedups. And we distinguish additive from relative accuracy of estimates, and black-box access to estimates from access to the model description; both distinctions matter in Sec.~\ref{sec:repro}.

\section{What can be benchmarked classically}\label{sec:bench}
{\color{black} We first give examples of what can be benchmarked classically. In Sec.~\ref{sec:repro} we ask at what point extending this classical access would also allow us to replace the quantum method.}
This section concerns mainly the first two aspects, benchmarkability and usefulness; constructing classical replacements is the subject of Sec.~\ref{sec:repro}. The recipe is the same throughout: a family of classically estimable expectations of the output law yields a benchmark for every score with a controlled expansion in that family. We work it out for parity moments (Sec.~\ref{sec:bench-gen}), where it is best developed, then turn to other sources (Sec.~\ref{sec:bench-beyond}) and to optimization (Sec.~\ref{sec:bench-opt}).

\subsection{Generative models with parity access: application scores and diversity}\label{sec:bench-gen}
{For illustration purpose, to show how benchmarks could relate to implicit gold standards, and what issues may arise, we now return to molecular generation for drug discovery. Computational predictors often estimate absorption, distribution, metabolism, excretion and toxicity (ADMET)~\cite{ekins2024}. For illustration, an application-dependent score $g(z)\in[0,1]$ could combine selected predictions, for example rewarding desirable absorption while penalizing toxicity or imposing acceptability constraints. We highlight there is no canonical scalar ADMET score, and this proxy does not capture the multi-objective drug-discovery task. Furthermore while, for a generator $q_\theta$, the mean $\E_{q_\theta}g$ may be one candidate benchmark, it is also clear that  a high mean alone is not useful: the highest mean would be in a Kronecker delta distribution, which gives no exploration and so implies no diversity or coverage which are obviously desirable in context. The latter properties may be completely independent from the score function $g$ of choosing. Good benchmarks should enable estimating various kinds of quantities.

We will give examples of accessible property scores and some concentration and diversity measures, without claiming that these fully capture drug discovery~\cite{polykovskiy2020,brown2019}.}

Before asking what can be estimated, recall what training already supplies. These models are trained by minimizing a loss which is, by construction, classically accessible; the question is whether that is enough.
{The distinction between loss and benchmark now becomes operational. Maximum mean discrepancy (MMD) is used to assess generative models~\cite{gretton2012} and as a training loss in several quantum Born-machine constructions~\cite{rudolph2023}. A well-optimized loss need not establish performance on independent scores or coverage, as comparisons of quantum and classical generators illustrate~\cite{raj2026}.}\footnote{Raj, Mathur and Perdomo-Ortiz study models with similar training losses but markedly different generalization behavior, including coverage of unseen valid outputs. These difficulties are familiar in classical generative modeling too; sample-based generalization measures need not be accessible through our Fourier-score estimators~\cite{gili2024}.} {Our technical question is different: \emph{can we estimate the expectation of an externally specified scoring program without sampling the quantum generator?}}\footnote{The loss need not control the benchmark. For instance, a score sensitive to high-order properties can have large reproducing-kernel norm under an MMD training kernel. The finite-error qualification and the possible role of inductive bias are discussed in Appendix~\ref{app:fourier}.}

\paragraph{Application scores.}
For the instantaneous quantum polynomial-time (IQP) quantum circuit Born machines of Refs.~\cite{vandenNest2010,recio2025}, certain parity expectations of the model are efficiently estimable classically. Earlier probability-based protocols also permit classical training, through a different estimation mechanism~\cite{kasture2022}. Writing $z,s\in\F_2^n$ and $\chi_s(z)=(-1)^{s\cdot z}$, denote these by
\[
 \widehat q_\theta(s)=\E_{z\sim q_\theta}\chi_s(z).
\]
Now take the ordinary Fourier expansion of a score on the Boolean cube, $g(z)=\sum_s\widehat g(s)\chi_s(z)$. Linearity gives
\begin{equation}\label{eq:score}
 \E_{q_\theta}g=\sum_s\widehat g(s)\widehat q_\theta(s).
\end{equation}

The training loss is a first example, and it needs no kernel to state. For a probability distribution $\Lambda$ over masks, consider
\[
 \mathcal L_\Lambda(q_\theta,D)=\E_{s\sim\Lambda}\bigl(\widehat q_\theta(s)-\widehat p_D(s)\bigr)^2,\qquad \widehat p_D(s)=\frac1{|D|}\sum_{x\in D}\chi_s(x),
\]
the $\Lambda$-weighted mean squared mismatch between the parity moments of the model and those of a dataset $D$. This is the squared MMD for the stationary kernel whose Fourier spectrum is $\Lambda$; for the Gaussian kernel, $\Lambda$ is a product distribution~\cite{rudolph2023,recio2025,shen2026}. It is computed directly from parity moments, by sampling masks $s\sim\Lambda$ (for efficiently samplable $\Lambda$, and with independent estimates for the two factors of the square). Note that it is quadratic in the model: in the language of Eq.~\eqref{eq:averages} it is a two-output score, like the collision probability below, namely the expectation over independent $z,z'\sim q_\theta$ of $g_D(z,z')=\E_{s\sim\Lambda}[(\chi_s(z)-\widehat p_D(s))(\chi_s(z')-\widehat p_D(s))]$, with smaller values better.

More generally, the key idea is to find an application score whose expansion, or a suitable approximation, contains sufficiently few accessible terms with controlled weights. We make this direct consequence of the existing moment estimators explicit.

\begin{proposition}[Accessible Fourier benchmarks]\label{prop:benchmark}
Suppose every $\widehat q_\theta(s)$ can be classically estimated to additive accuracy $\delta$ in time $\poly(n,1/\delta)$. {\color{black} If a quality function $g$ admits an explicitly given approximation} $\widetilde g(z)=\sum_{s\in S}c_s\chi_s(z)$ with $|S|$ and $\sum_{s\in S}|c_s|$ polynomially bounded, and $\|g-\widetilde g\|_\infty\le\varepsilon$, then $\E_{q_\theta}g$ can be classically estimated to additive accuracy $\varepsilon+\eta$ in time polynomial in $n,1/\eta$ and the stated bounds.
\end{proposition}
This is a direct consequence of earlier estimators, not a new IQP simulation theorem; see Appendix~\ref{app:fourier}. The same idea also works with a polynomially bounded Fourier $\ell_1$-norm when signed Fourier terms can be efficiently sampled using bounded unbiased moment estimators. Importantly, one need not always expand the scoring function explicitly. 
We note that, as one possible way to obtain such expansions, there are well-known efficient algorithms which extract the large Fourier coefficients from functions accessible even as just black boxes, such as the well-known Goldreich-Levin algorithm; the approximation they give is accurate on average over uniformly random inputs, which is weaker than the accuracy at every input assumed in Proposition~\ref{prop:benchmark}.
The next two results give concrete examples of scoring programs for which this can work, i.e. which have sufficiently well-controlled Fourier expansions (a small Fourier $\ell_1$-norm suffices; sparsity is not needed). We identify $z\in\{0,1\}^n$ with $x\in\{-1,1\}^n$ via $x_i=(-1)^{z_i}$ in the following statements, and use $\E_{q_\theta}g$ for the resulting expectation.

\begin{proposition}[Decision-tree benchmarks]\label{prop:tree}
Let $g:\{-1,1\}^n\to[-1,1]$ be the score computed by a binary decision tree {\color{black} with $\ell$ leaves, each with value in $[-1,1]$. Suppose each requested parity moment of $q_\theta$ admits an efficient bounded unbiased classical estimator. Then $\E_{q_\theta}g$ can be estimated to additive error $\eta$ with failure probability at most $\delta$ using $O(\ell^2\eta^{-2}\log(1/\delta))$ parity-estimator calls and polynomial additional work per call, regardless of the tree depth. Efficient additive-error parity estimators also suffice for a polynomial-time algorithm, with additional precision and confidence amplification as detailed in Appendix~\ref{app:fourier}.}
\end{proposition}
The estimator samples a root-to-leaf path, then a random subset of its tested bits, obtaining a signed Fourier term. Thus polynomially many leaves suffice even when explicitly listing the Fourier expansion would be exponential; see Appendix~\ref{app:fourier}. This is closely analogous to sampling Fourier terms in suitable MMD estimators. Decision trees and their bounded ensembles can therefore provide concrete application-defined scores, for instance on binary molecular fingerprints.

\begin{lemma}[Polynomial-activation neural-network benchmarks]\label{lem:poly-network}
Suppose a polynomial-description-size feed-forward network computes $g:\{-1,1\}^n\to[-1,1]$, has $L$ nonlinear layers with polynomial activations of degree at most $d$, and a linear readout, with rational parameters of polynomial bit length. Then $g$ {\color{black} has Fourier degree at most $D=\min(n,d^L)$ and at most $M(n,D)=\sum_{k=0}^{D}\binom nk$ nonzero Fourier coefficients.} Moreover, $\|\widehat g\|_1\le\sqrt{M(n,D)}$. For fixed $L,d$, these coefficients, and hence $\E_{q_\theta}g$ given efficiently estimable parity moments, are classically accessible in polynomial time.
\end{lemma}
{The lemma gives a formal polynomial-time upper bound, not a guarantee of practical efficiency.} The explicit expansion can cost $n^{O(d^L)}$ operations: four layers of quartic activations permit $D=256$, potentially prohibitive for realistic input sizes. Particular networks may have much simpler spectra, and spectral sampling or additional coefficient structure could do better (Appendix~\ref{app:fourier}). Conversely, an arbitrary scientific predictor need not admit a useful approximation by either class. The point is that familiar families of scoring programs provide examples where performance expectations are accessible at least in principle.

\paragraph{Can these scores be gamed?}
{{For a single such decision-tree-type score on unrestricted bitstrings, one can \emph{optimize the benchmark itself} (and hence obtain a spoofer):} choose a highest-valued feasible leaf and repeatedly output a compatible bitstring. This maximizes $\E_q g$ over all distributions, but generally does not reproduce the trained {generator's} distribution in TV, nor its other possibly desirable properties. As stressed above, that is not the notion of reproduction examined in this note.}
{Unlike for decision trees, however, even maximizing a single score from the network class of Lemma~\ref{lem:poly-network} can be \textup{NP}-hard:\footnote{At the time of writing of this note, suggesting that something was NP-hard was still considered a reason to think it cannot be efficient. Also Factoring was considered intractable. One cannot be quite as confident this will also be true next week. Or perhaps separations get proven! Who knows!} a one-hidden-layer network with quadratic activations can encode MaxCut (Appendix~\ref{app:fourier}). This concerns benchmark optimality, not whether a classical algorithm can beat a particular quantum generator on that score.}

\paragraph{Diversity and concentration.}
Other accessible benchmarks address aspects of \emph{diversity and concentration}. A high average {predicted property score} alone does not prevent a generator from repeatedly proposing the same molecule. For $Z,Z'$ drawn independently from $q$, define the \emph{collision probability}
\begin{equation}\label{eq:collision}
 C(q)=\Pr[Z=Z']=\sum_z q(z)^2
     =\E_{s\sim\mathrm{Unif}(\F_2^n)}\widehat q(s)^2.
\end{equation}
The last equality is Parseval's identity and, importantly, can be estimated by sampling \emph{random Fourier masks}: we do not need to recover exponentially many coefficients. It equals one for a point mass and $1/m$ for a uniform law over $m$ outputs. Its reciprocal is an effective support-size indicator, but its additive estimation does not resolve exponentially small values to relative accuracy. Writing $p_{\max}=\max_z q(z)$, one has $p_{\max}^2\le C(q)\le p_{\max}$ and $C(q)\ge1/|\operatorname{supp}q|$. Thus inverse-polynomial additive estimates can detect substantial concentration and exclude support on a specified polynomial number of outputs when the precision is adequate; they do not certify exponentially large effective support or meaningful chemical coverage. We can also concentrate the diversity test on \emph{high-scoring outputs}, as follows.

\begin{proposition}[Collision and quality-weighted diversity benchmarks]\label{prop:collision}
Suppose arbitrary parity moments of $q$ admit uniform polynomial-time classical additive estimates. Then $C(q)$ can be estimated to inverse-polynomial additive accuracy in classical polynomial time. Suppose additionally that a score $g:\{0,1\}^n\to[0,1]$ has an explicitly computable polynomially bounded Fourier expansion, or the controlled signed Fourier-term estimator of Proposition~\ref{prop:tree}, and $\mu=\E_qg\ge1/\poly(n)$. Define $q_g(z)=q(z)g(z)/\mu$. Then the \emph{quality-weighted collision probability}
\begin{equation}\label{eq:weightedcollision}
 C(q_g)=\frac{\E_{s\sim\mathrm{Unif}(\F_2^n)} a_s^2}{\mu^2},
 \qquad a_s=\E_{Z\sim q}[g(Z)\chi_s(Z)]
\end{equation}
can likewise be estimated to inverse-polynomial additive accuracy in classical polynomial time.
\end{proposition}

The proof in Appendix~\ref{app:fourier} also covers polynomial-leaf trees without expanding their Fourier spectra. This is a simple consequence of Fourier orthogonality, not a new circuit simulation algorithm. Collisions and their quality-weighted version assess repeated outputs and concentration of high-scoring proposals; they do \emph{not} establish coverage of chemically distinct scaffolds or modes. In particular, $q_g$ is a score-weighted distribution, not necessarily the law conditioned on exceeding a quality threshold. For example, $\E_{Z,Z'}d_H(Z,Z')=\frac12\sum_i(1-\widehat q(e_i)^2)$ gives a second, efficiently accessible pairwise-dispersion statistic, but Hamming distance between molecular encodings need not express chemical diversity. Pairwise chemical-similarity kernels or probabilities of preselected molecular families can also be benchmarked when their relevant Fourier or product-basis expansions are tractable. We emphasize this is not guaranteed for arbitrary molecular descriptors. As in standard molecular benchmarks~\cite{polykovskiy2020,brown2019}, novelty, reference-space coverage and diversity therefore need separate 
interpretation. Bitstring collision counts distinct \emph{encodings}, not necessarily distinct chemical structures, unless a canonical or injective encoding is used.

Further elementary extensions include fixed-order score moments $\E_qg^j$, score correlations $\E_qgg'$, and suitable two-output kernels such as MMD, whenever the products retain efficiently controlled representations. Higher fixed-order collision probabilities admit analogous random-parity formulas. None of this makes arbitrary sample-based generalization or coverage metrics classically accessible.

\subsection{Beyond IQP}\label{sec:bench-beyond}
The opportunity is not limited to IQP. Classically trained, quantum-deployed BosonSampling Born machines, spectral Born machines and quantum Fourier generative models use other classes of accessible expectations~\cite{kurkinboson2026,huang2026spectral,tuysuz2026}; the Fourier/correlator viewpoint has also been examined from a dequantization perspective~\cite{herrerogonzalez2025}. More broadly, new \emph{classical observable-simulation algorithms} can provide new benchmark estimators whenever the task score has a controlled representation in the observables they estimate. The investigation into classically trainable, quantum-deployable models is currently very active, and it is possible that some of the models below have already been proposed in the literature in recent days. I reference all I could easily find; some may then be new. For example, for a depth-$d$ nearest-neighbor circuit on a two-dimensional lattice, Theorem~5 of Bravyi, Gosset and Movassagh~\cite{bravyigossetmovassagh2021} estimates to additive error $\delta$, with success probability at least $2/3$, the expectation of a tensor product of \emph{Hermitian single-qubit factors $O_j$ with $\|O_j\|\le1$}, in time $n\delta^{-2}2^{O(d^2)}$. {\color{black} Taking the factors to be $I$ or $Z$ supplies every parity moment to additive accuracy, so the same Fourier-accessible scores, including the decision-tree scores by the additive-estimator variant of Proposition~\ref{prop:tree}, and suitable MMD losses can be evaluated for these circuits at fixed depth.} Such losses could be used in a classical optimization loop; this does not guarantee efficient convergence. {\color{black} Worst-case exact sampling is nevertheless hard for some such shallow two-dimensional circuits under standard polynomial-hierarchy assumptions~\cite{terhaldivincenzo2004,napp2022}. This is not a constant-TV sampling-hardness result; see the discussion in Appendix~\ref{app:structure}.} Other sparse IQP architectures have separately motivated conditional sampling hardness and lower-weight-frequency trainability~\cite{shen2026}; their claims cannot simply be transferred to the present architecture. Theorem~1 of Ref.~\cite{bravyigossetmovassagh2021} supplies still different product-observable benchmarks, {\color{black} with relative-error estimates for products of single-qubit factors sufficiently close to the identity.} Its strong-output-noise sampling consequence is mostly asymptotic: at moderate sizes the uniform law may already be close to the very heavily noised output. We discuss the precise regime and attribution in Appendix~\ref{app:meanvalues}.

{Another source is the \emph{dynamical Lie algebra} of the circuit generators. The $\mathfrak g$-sim framework of Goh et al.~\cite{goh2025} computes expectations and gradients when the relevant observables evolve within an efficiently represented, polynomial-dimensional invariant operator space and the required initial-state expectations are accessible. This may supply scores for generative models or optimization algorithms, independently of shallow-circuit geometry. As with the shallow-circuit method, efficient estimation of selected observables is not a generic output sampler; whether sampling remains hard for any particular benchmarkable family is a separate question.}

It helps to sort the benchmarks of Sec.~\ref{sec:bench-gen} by the parity weight they require. The scores of Lemma~\ref{lem:poly-network} need only parities of weight at most $D$, decision trees of depth $k$ only weight at most $k$, and the Hamming dispersion only weight one; at constant weight these are available for any constant-depth circuit on a product input through its backward light cones, with no IQP structure. The collision benchmarks of Proposition~\ref{prop:collision} instead use uniformly random masks, of typical weight $n/2$, so the estimator given here relies on parities of arbitrary weight.

All of the above are expectation values of diagonal observables, that is, combinations of parity moments of the output law. Other quantities can sometimes be estimated classically as well, for instance expectations of observables that are not diagonal in the measurement basis, or individual output probabilities. How to turn these into task-relevant benchmarks is open, and there may be ways. In the other direction, Sec.~\ref{sec:repro-positive} shows that access to conditional information would already be too much: it yields a classical sampler.

Which \emph{application-relevant} performance measures have tractable classical estimators, at useful finite sizes, is a substantial open question. Separately, efficient training and benchmarking do not establish that a particular \emph{trained} output distribution is classically hard to sample~\cite{bremner2016,herbst2025}.

\subsection{Optimization: expected quality without solutions}\label{sec:bench-opt}
{For optimization, we similarly ask which performance properties of the actual quantum algorithm can be predicted classically, leaving the question of constructing a classical replacement to Sec.~\ref{sec:repro-opt}.} The contrast with generative modeling is that an optimizer has a specified objective: matching its solution-finding capability does not require matching its output law.
The structure parallels Sec.~\ref{sec:bench-gen}: the gold standard is the threshold-success probability and attainable threshold of Sec.~\ref{sec:setting-tasks}, the accessible quantities are low moments of the score, and the gap is between moments and tails.
We give two examples of benchmarks that can be predicted without generating outputs.

The first is decoded quantum interferometry (DQI), which initially prompted this line of discussion for the author. For concreteness, consider the problem of optimal polynomial intersection (OPI), where $x$ specifies a set of constraints on a polynomial, and an output $z=A(x)$ specifies its coefficients; $f_x(z)$ is the fraction of constraints satisfied. DQI uses quantum interference together with a decoding routine to favor high-scoring assignments~\cite{jordan2025}. Under the ideal decoding promise for the structured OPI family under consideration, the \emph{actual expected score} $b_A(x)$ has an exact finite-size expression computable from public parameters, without sampling DQI (with the semicircle law as a balanced asymptotic form). This supplies information about performance of the proposed optimizer itself, rather than a surrogate. In particular, writing $\mu=b_A(x)$, boundedness $0\le f_x\le1$ gives
\begin{equation}\label{eq:threshold}
 \Pr_{z\sim A(x)}[f_x(z)\ge t]\ge\frac{\mu-t}{1-t},\qquad t<\mu.
\end{equation}
For every threshold $t<\mu$, this is a finite-size \emph{lower bound} on the fraction of runs attaining score at least $t$: if the right-hand side is inverse-polynomial, polynomially many shots suffice to find such a solution with high probability. This is the operational statement; an individual output string can have exponentially small probability, even when the event of obtaining a good score is likely. More generally, the same mean is compatible with different upper tails, including an inverse-polynomial probability of producing an excellent solution. Such behavior need not be pathological; the mean alone does not characterize best-of-many-run performance.\par
\emph{What does this certify?} The accessible mean certifies thresholds \emph{below} $\mu$, but does not determine $T_{A,\gamma}$: a small mean can conceal excellent solutions appearing with inverse-polynomial probability. In a balanced structured OPI regime, the predicted asymptotic mean is about $0.933$, compared with $0.75$ for a particular Prange-type classical comparator~\cite{jordan2025}. A separate folded-OPI oracle lower bound excludes certain classical threshold achievements under membership-query access~\cite{kramer2026}; this result is, however, restricted to that oracle model. Within that model it is nevertheless an instance of what this note asks about: the expected DQI score is determined by public parameters, and by Eq.~\eqref{eq:threshold} it certifies a non-negligible probability of exceeding a quality which, on randomly drawn instances, no classical algorithm reaches with polynomially many queries, except with negligible probability. Classical benchmarkability and a provable advantage thus coexist there. This is a single example and a query separation: whether an advantage remains when the acceptance sets are given explicitly, so that classical algorithms may exploit their structure, is open. Neither comparison establishes a general wall-clock advantage. It remains possible that the practically attainable best-of-polynomially-many DQI score is better than its mean-based lower bounds indicate. Some higher moments can be computed in an idealized OPI regime, with degree restrictions~\cite{gilfustermcmc2026}; further comparisons and technical qualifications are in Appendix~\ref{app:opt}.

The second example is the quantum approximate optimization algorithm (QAOA). For MaxCut, a measured bitstring $z$ specifies a cut and the objective $C_G(z)=\sum_{(i,j)\in E}(z_i\oplus z_j)$ counts its crossing edges. Put $F(z)=C_G(z)/|E|\in[0,1]$. QAOA's actual expected cut fraction is
\[
 \mu=\E_{z\sim\mathrm{QAOA}}F(z)=\frac1{|E|}\sum_{(i,j)\in E}\left\langle\frac{I-Z_iZ_j}{2}\right\rangle.
\]
{\color{black} At fixed QAOA depth $p$ and bounded graph degree, each term is determined by a bounded-radius backward causal cone.

\emph{How far beyond the mean?} The mean already gives quite a lot of information in this regime: the cut fraction is concentrated, and the dependency-graph bound in Appendix~\ref{app:opt} gives
\[
 T_{A,\gamma}(x)\le\mu+\sqrt{\frac{(\Delta+1)\log(1/\gamma)}{2|E|}},
\]
where $\Delta=O(1)$ is the maximum degree of the graph of overlapping cones. Thus polynomially many runs can only give an improvement of order $O(\sqrt{\log n/|E|})$ above the mean with non-negligible probability. Higher score moments can nevertheless certify a finite-size improvement above the mean without running the circuit:}
\begin{proposition}[Fixed-order QAOA score benchmarks]\label{prop:qaoamoments}
For fixed depth $p$, bounded interaction degree and any fixed integer $j\ge1$, the moment $\E F^j$ is classically computable in {\color{black} time polynomial in $n$ and the requested number of precision bits $b$, to additive error $2^{-b}$, from the ideal QAOA circuit (assuming gate entries are computable to $b$ bits in polynomial time).} In particular, let $\mu=\E F$, $v=\E(F-\mu)^2>0$, $\sigma=\sqrt v$ and $K=\E(F-\mu)^4/v^2$. Then
\begin{equation}\label{eq:qaoatail}
 \Pr[F>\mu]\ge\frac1{4K},\qquad
 \Pr\!\left[F\ge\mu+\frac{\sigma}{4\sqrt K}\right]\ge\frac1{16K}.
\end{equation}
\end{proposition}
The same calculation yields a broader family of \emph{score-defined} benchmarks: whenever $m_j=\E F^j$ is accessible for $0\le j\le r$, a polynomial $H(t)=\sum_{j=0}^r a_jt^j$ has accessible expectation $\E H(F)=\sum_{j=0}^r a_jm_j$. If $H$ approximates a continuous desired quality statistic $h$ uniformly within $\epsilon$, and the moments are estimated to errors $\delta_j$, the resulting error in $\E h(F)$ is at most $\epsilon+\sum_j|a_j|\delta_j$. This is the optimization counterpart of the Fourier-score construction, although large degrees or coefficients may make it impractical. Discontinuous threshold indicators additionally require control of mass near the threshold.

Each fixed-order moment is a sum of polynomially many local-observable expectations with bounded causal cones. The fourth-moment inequalities follow from H\"older and Cauchy--Schwarz (Appendix~\ref{app:opt}); when the computed kurtosis $K$ is moderate, they certify a non-negligible probability of scores \emph{strictly above the mean}, something a mean-only lower bound cannot do. {They characterize the quantum output scores without, by themselves, constructing solutions of that quality or comparing against a given classical optimizer.} {\color{black} For example, when $v=\Theta(1/|E|)$ and $K=O(1)$, the certified improvement is of order $1/\sqrt{|E|}$, consistent with the concentration scale. The finite-size scaling and a variance-only bound are discussed in the appendix.}

For an illustration, depth-one QAOA on triangle-free 3-regular MaxCut graphs at suitable fixed angles has $\mu=1/2+1/(3\sqrt3)\simeq0.69245$~\cite{farhi2014,wang2018}. The simpler mean-only inequality~\eqref{eq:threshold} gives $\Pr[F\ge0.68]\ge0.0389$ at every allowed size; it can be loose, and this number is \emph{not} derived from Proposition~\ref{prop:qaoamoments}. {For this particular graph family, a one-step classical local algorithm is known to achieve a higher expected cut fraction than depth-one QAOA~\cite{hastings2019}. This is a comparison of \emph{different optimization algorithms}, not a consequence of the classical accessibility of QAOA moments. The latter tells us about the quantum algorithm's performance but does not, on its own, construct solutions of comparable quality.} More substantially, Basso et al.~\cite{basso2022} give an iterative classical evaluation of QAOA performance at higher depth for large-girth regular MaxCut and related models. They explicitly separate predicting the quality from using a quantum computer to produce a string with that quality; this is a prior example of the distinction motivating our note.

{The DQI and QAOA examples illustrate how quantum optimization performance can be predicted without (directly) producing solutions. We return to whether such information can construct comparable solutions in Sec.~\ref{sec:repro-opt}, without assuming that the global benchmarks above supply the necessary conditional information.}

\section{When does classical access imply classical reproduction?}\label{sec:repro}
{Section~\ref{sec:bench} described performance information accessible without producing the quantum outputs. {\color{black} We now ask what kinds of classical access to such information would be impossible for an algorithm with the corresponding quantum advantage, because they would suffice to construct a classical replacement.} In particular, the benchmarks calculated in Sec.~\ref{sec:bench} need not themselves supply the stronger information considered here. As explained in Sec.~\ref{sec:setting-levels}, for generative models we study \emph{simulation}, because there it is hardest to know how benchmarks pertain to the gold standard: TV-close sampling, which preserves every bounded output score, including properties not represented by the chosen benchmarks. This is stronger than matching the announced benchmarks (spoofing, which is treated in companion work~\cite{kurkinmoltenidunjko2026}) and need not be necessary for application usefulness. For optimization, Sec.~\ref{sec:repro-opt} instead examines a {\color{black} sufficient, objective-independent event-preservation condition for retaining efficient good-solution finding}. The gap between estimating selected scores and either form of reproduction does not, by itself, establish an application advantage.}\footnote{Total variation is a criterion for simulation here, not a proposed empirical generative benchmark. {\color{black} Given only independent samples from an unknown law $q$ on $N=2^n$ outcomes, distinguishing $q=U_N$ from $\TV(q,U_N)\ge\varepsilon$ for a fixed positive constant $\varepsilon$, with success probability at least $2/3$, requires $\Omega(\sqrt N)$ samples in the worst case~\cite{paninski2008}. Estimating TV distance itself is a different and generally more demanding statistical problem~\cite{valiant2015}.}} {Some output quantities considered below, notably conditional probabilities, need not themselves be task-relevant benchmarks. {\color{black} The impossibility implication applies to the actual information access assumed by each reduction, not to an arbitrary benchmark that can be calculated from it.} Nor do we claim they are classically accessible for the examples in Sec.~\ref{sec:bench}: we ask whether extending classical estimation access to such information would enable reproduction. We begin with a black-box setting where only expectation estimates are available, then examine how knowing the circuit architecture changes the answer.}

A handful of global statistics may say little about the outputs; stronger classical access can sometimes make output generation possible, yet even extensive approximate global statistics need not do so. {\color{black} At one extreme, an efficient classical estimator of the acceptance probability of a bounded-error quantum decision algorithm, to additive error strictly below half its known completeness--soundness gap, would put the corresponding language in BPP.}
The statements about sampling concern what follows \emph{in general}, and we do not aim to establish sampling hardness for any particular trained generator.
Of the results below, Sec.~\ref{sec:repro-fourier} and Proposition~\ref{prop:sampler} are specific to parity moments; the statistical-query limit, the conditional route and the dominating samplers are not. Table~\ref{tab:access} summarizes what follows from each kind of access.

\begin{table}[t]
\centering\small
\begin{tabular}{@{}R{5.7cm}R{7.3cm}R{1.5cm}@{}}
\hline
Classical access assumed & What follows & Where\\
\hline
All parity moments, to inverse-polynomial additive error & the output law is not determined in TV, whatever the postprocessing & Sec.~\ref{sec:repro-fourier}\\
Any bounded test, adaptively, to inverse-polynomial additive error, without the model description & no TV-close sampler in general & Sec.~\ref{sec:repro-sq}\\
Next-bit conditionals for every prefix, to additive $O(\varepsilon/n)$ & $\varepsilon$-simulation & Sec.~\ref{sec:repro-positive}\\
Parity moments and an explicit polynomial-size Fourier support & $\varepsilon$-simulation (Proposition~\ref{prop:sampler}) & Sec.~\ref{sec:repro-positive}\\
The circuit description & can turn a black-box impossibility into an exact sampler (Clifford IQP), but need not help in general & Sec.~\ref{sec:repro-circuit}\\
A bound $2^nC(q)\le c$ on the collision probability & uniform sampling is a $(\kappa,c/(4\kappa))$-dominating sampler & Sec.~\ref{sec:repro-opt}\\
Next-bit conditionals for all but the last $O(\log n)$ bits & a $(\poly(n),\varepsilon)$-dominating sampler, which need not be a simulation & Sec.~\ref{sec:repro-opt}\\
\hline
\end{tabular}
\caption{Kinds of classical access considered in this section and what each implies for classical reproduction.}
\label{tab:access}
\end{table}

\subsection{Additive Fourier information has substantial limits}\label{sec:repro-fourier}
The IQP estimates are additive: an estimated parity moment may differ from the true value by an inverse polynomial. It is tempting to think that asking for \emph{all} parity moments would pin down the distribution, since their exact values determine every output probability by Fourier inversion. The qualification ``exact'' matters.

{\color{black} There are distributions supported on at most $2^{\lfloor n/2\rfloor}$ strings whose nontrivial parity moments differ from those of the uniform distribution by at most $O(\sqrt n\,2^{-n/4})$, yet whose TV distance from uniform is at least $1-2^{-\lceil n/2\rceil}$ (see Appendix~\ref{app:tv} and the small-bias construction of Ref.~\cite{naornaor1993}). Thus even a list of all moments at inverse-polynomial additive accuracy does not determine the distribution information-theoretically, regardless of the postprocessing time. For any fixed inverse-polynomial tolerance, polynomial-size supports already suffice for this obstruction.} Conversely, Fourier inversion and Parseval imply that if every one of the $2^n$ parity moments is supplied to error at most $\delta$, the signed Fourier reconstruction has $\ell_1/2$ error at most
\begin{equation}\label{eq:fouriertv}
 \frac12\sqrt{2^n-1}\,\delta.
\end{equation}
Thus exponentially accurate moments suffice, even by exponential-time reconstruction, to control total variation at constant accuracy. Inverse-polynomial additive estimates generally do not. This is an information-theoretic precision gap; its proof and the distinction from relative error are in Appendix~\ref{app:tv}.

These observations do \emph{not} show that a generator trained with a weak loss is useless. No practical generative model is normally validated by reconstructing an arbitrary high-dimensional distribution in total variation from polynomially many samples. The reason to separate loss from benchmark is exactly that a useful inductive bias may produce properties which the loss alone does not certify. Our present question is narrower: whether stronger \emph{classical access to expectations} would necessarily imply a TV-close classical sampler.

\subsection{Adaptive access to broader tests: a statistical-query limit}\label{sec:repro-sq}
We can push beyond the expectations currently available for IQP and bosonic models. The question is: what if the accessible expectations are not just parity moments, but $\E_q g$ for \emph{any} bounded function $g$ of our choosing? In practice $g$ would have to be efficiently computable, but the negative answer below holds even without this restriction. We allow polynomially many such functions, chosen adaptively after seeing the earlier answers. The claim is that, as long as the error is still additive and inverse-polynomial, this is still not enough to fix the distribution: distributions that are far apart in total variation remain indistinguishable. The proof goes via results on statistical-query learning.

The connection is to statistical-query learning~\cite{kearns1998}: its examples distinguish observing samples from obtaining approximate expectations of tests on those samples. We use one such example \emph{as a generative distribution}, not as a supervised-learning task. Draw $x$ uniformly and set $y=s\cdot x\pmod2$ for a hidden string $s$; each pair $(x,y)$ is now one output of $q_s$. Ordinary samples reveal $s$ by linear algebra, while polynomially many adaptive bounded expectation queries with inverse-polynomial additive tolerance need not reveal it, even with unlimited postprocessing. Indeed, for distinct secrets the laws $q_s$ are at TV distance $1/2$, so a common oracle transcript compatible with many secrets cannot determine a TV-close sampler for all of them. We sketch the standard statistical-query argument in Appendix~\ref{app:sq}; for directly related statistical-query-versus-sample learnability results for Clifford-circuit output distributions see Ref.~\cite{hinsche2021}.

There are two crucial qualifications. First, as mentioned, the bound applies to black-box expectation queries: the string $s$ is not given in the model description. Quantum circuits, in contrast, are typically supplied with their full gate descriptions. Second, the result concerns \emph{inverse-polynomial additive error}. An exponentially more precise oracle can resolve distinctions that are hidden at polynomial precision; the statistical-query lower bound should not be read as a claim about arbitrary precision. For example, $n$ suitably chosen bounded expectation queries at sufficiently small precision, strictly below $2^{-(n+1)}$, already reveal all bits of the hidden parity (Appendix~\ref{app:sq}). These distinctions are essential when translating information-theoretic observations into statements about concrete quantum models.

{\color{black} For parity-moment access, precision is not the only issue. For the hidden-parity distribution just discussed, write $t=(s,1)$ so that the law is uniform on $H_t=\{z:t\cdot z=0\}$. Its Fourier support is $\{0,t\}$, with coefficient one at both indices. Even exact individual parity queries therefore amount to an equality test for the hidden mask $t$: polynomially many queries need not find it among the $2^n$ possibilities. The observation above about exponential precision thus concerns general bounded tests, not individual parity queries. In Sec.~\ref{sec:repro-circuit} we return to this example with the circuit description given.}

\subsection{\texorpdfstring{\textcolor{black}{Two positive routes: conditional information and known Fourier support}}{Two positive routes: conditional information and known Fourier support}}\label{sec:repro-positive}
{\color{black} The negative examples do not exclude constructive algorithms. We give two sufficient routes to classical generation: access to conditional probabilities, and access to an explicit set containing the Fourier support. Neither is necessary.}

\emph{Conditional access.} If we can estimate $q(z_i=1\mid z_1\ldots z_{i-1}=u)$ to additive $O(\varepsilon/n)$ for every feasible prefix $u$, then sequentially sampling the bits gives a classical distribution within $O(\varepsilon)$ total variation of $q$~\cite{jvv1986}. Suitable relative-error estimates of prefix probabilities are another route. This is much stronger than unconditional inverse-polynomial additive marginal access: conditioning on an exponentially unlikely prefix may demand exponentially greater absolute precision. Even exact (hence multiplicatively accurate) probabilities of \emph{individual} strings do not in general give an efficient black-box sampler; for a point mass on an unknown marked string, the probability oracle is just an equality test and sampling requires finding the mark. Estimates of \emph{prefix} probabilities, rather than point probabilities, are what make sequential generation possible. There are reasons not to expect such conditional estimates cheaply in general: postselected IQP computations capture $\mathrm{PP}$~\cite{bremnerjozashepherd2011}, so an efficient uniform estimator for their arbitrary postselected acceptance probabilities to sufficiently small constant additive error would have implausibly strong complexity consequences. This concerns potentially exponentially unlikely conditioning events, not ordinary marginals of a particular trained model. In optimization, conditional \emph{expected scores} offer an analogous sufficient route to finding good solutions (Appendix~\ref{app:opt}). For some classically simulable models conditional access is available, for example for product distributions, Clifford circuits~\cite{aaronsongottesman2004}, nearest-neighbour matchgate circuits~\cite{terhaldivincenzo2002} and circuits with efficient matrix-product descriptions~\cite{vidal2003}. We note that the condition is also not necessary: already for many classical models that are easy to sample, such as a feed-forward network applied to random noise, computing these quantities is not tractable.

{\color{black} \emph{Known Fourier support.} Suppose we are given some additional information about the distribution, namely an explicit small set of Fourier indices containing all its nonzero coefficients. This information need not come from a circuit description. The following elementary sufficient condition illustrates its value.}

\begin{proposition}[Known Fourier support gives a sampler]\label{prop:sampler}
Suppose a distribution $q_\theta$ on $\{0,1\}^n$ has classically estimable parity moments to arbitrary inverse-polynomial additive accuracy, {\color{black} and we are explicitly given a set $S\subseteq\F_2^n$ of polynomial size containing every nonzero Fourier coefficient of $q_\theta$.} Then a classical algorithm can produce samples within any prescribed inverse-polynomial total variation error in polynomial time.
\end{proposition}
Indeed, the supplied Fourier support and estimated moments give the density ratio $2^nq_\theta(z)=\sum_{s\in S}\widehat q_\theta(s)\chi_s(z)$. The hypothesis enforces $q_\theta(z)\le |S|2^{-n}$ at every $z$, so it covers distributions with point probabilities at most a polynomial factor above uniform. The density ratio is a nonnegative polynomially bounded function, and uniform-proposal rejection sampling works in polynomial expected time. Controlled approximation, clipping, and normalization give the stated TV error; details are in Appendix~\ref{app:structure}. The extra promise is consequential: without knowing $S$, efficient queries only supply coefficients at selected indices, whereas with $S$ in hand we can reconstruct and evaluate the \emph{entire} density ratio at any proposed string. Since that ratio is polynomially bounded, rejection sampling becomes efficient. {\color{black} The proposition does not claim that finding $S$ from a generic quantum circuit is easy. The bound on point probabilities alone already makes uniform sampling an $|S|$-dominating sampler in the sense of Sec.~\ref{sec:setting-levels}, even without knowing the indices in $S$.}

\emph{Parity access and poly-boxes.} Additive access to all parity moments already gives additive estimates of the probability of any outcome on any subset of the bits. For a prefix $u\in\{0,1\}^k$, for instance, $q(u)=\E_{s}\,(-1)^{s\cdot u}\,\widehat q(s)$, with $s$ uniform over the masks supported on the first $k$ positions, an average of bounded terms that can be estimated by sampling $s$ (this is the path-indicator identity behind Proposition~\ref{prop:tree}). Such an estimator is a \emph{poly-box} in the sense of Pashayan, Bartlett and Gross~\cite{pashayan2020}, who already observe that IQP circuits admit one. They show that $\varepsilon$-simulation is strictly stronger: under plausible complexity assumptions IQP circuits cannot be $\varepsilon$-simulated although they admit a poly-box, whereas the two notions become equivalent when the output distribution is promised to be sparse~\cite{schwarz2013,pashayan2020}. Proposition~\ref{prop:sampler} is a Fourier-side counterpart of the latter statement, with one difference: the heavy outputs can be located from the poly-box estimates themselves, whereas a sparse Fourier support cannot in general be found from parity queries (the hidden-parity example of Sec.~\ref{sec:repro-sq}) and is therefore assumed to be given. What separates a poly-box from the conditional route above is precision: additive estimates of prefix probabilities do not give the conditionals of unlikely prefixes.

An additional illustration appears in Appendix~\ref{app:meanvalues}: Theorem~1 of Bravyi, Gosset and Movassagh~\cite{bravyigossetmovassagh2021}, which gives relative estimates of certain product observables, also yields a classical sampler for sufficiently strongly bit-flip-noised outputs of constant-depth circuits. This concerns the \emph{noisy} distribution, not the ideal quantum output.

\subsection{\texorpdfstring{\textcolor{black}{How the circuit description changes the answer: an IQP example}}{How the circuit description changes the answer: an IQP example}}\label{sec:repro-circuit}
{\color{black} Proposition~\ref{prop:sampler} assumes that a small set containing the Fourier support is explicitly supplied, not merely that individual coefficients can be queried. Can the circuit description itself provide this information, or otherwise enable classical sampling when black-box expectation queries are insufficient? A deliberately simple IQP example answers yes.}

A Clifford subfamily of IQP circuits can produce the uniform distribution over
\[
 H_t=\{z\in\F_2^N:t\cdot z=0\},\qquad t\in\F_2^N\setminus\{0\}\text{ a bitstring}.
\]
For odd $N$, this can be done for \emph{every} nonzero $t$, using only commuting $CZ$ and $Z$ gates between Hadamard layers; a construction is in Appendix~\ref{app:structure}. The output has exponentially many possible strings, not a single highly probable output. {\color{black} If $t=(s,1)$ is hidden, the resulting distribution is the hidden-parity statistical-query example above.} If the circuit is given, however, stabilizer simulation or Gaussian elimination reveals the support hyperplane and provides an exact classical sampler~\cite{aaronsongottesman2004}. Related statistical-query versus sample-learning separations for Clifford output distributions were studied by Hinsche et al.~\cite{hinsche2021}; the present construction is only an elementary illustration.

This intentionally easy subfamily illustrates the following general point: a black-box limitation for expectation queries is not a lower bound for algorithms given the model description. {\color{black} For a separate, description-given complexity-theoretic example, individual parity moments of IQP circuits are efficiently estimable to additive precision, while the approximate-sampling hardness results of Bremner, Montanaro and Shepherd~\cite{bremner2016} exclude a uniform polynomial-time classical sampler for their IQP families at a sufficiently small constant TV error, assuming the corresponding average-case hardness conjecture and non-collapse of the polynomial hierarchy. This is evidence for a separation even given circuit descriptions, not a hardness result for an individual trained generator.} {\color{black} There is, however, a qualification regarding the amount of information we can extract in this regime. For a distribution with $C(q)=O(2^{-n})$, Eq.~\eqref{eq:collision} gives $\E_{s\sim\mathrm{Unif}(\F_2^n)}\widehat q(s)^2=O(2^{-n})$, so by Markov's inequality the fraction of masks with $|\widehat q(s)|\ge 2^{-n/4}$ is $O(2^{-n/2})$. Thus almost all parity moments are exponentially small and additive inverse-polynomial estimates need not resolve them. This does not preclude useful benchmarks built from specially selected moments. We return to another consequence of this collision bound for optimization in Sec.~\ref{sec:repro-opt}.} More sophisticated architecture-dependent examples exist. In certain anticoncentrated IQP families, output noise suppresses high Fourier modes enough to permit approximate classical sampling at constant total variation accuracy~\cite{bremner2017}. Likewise, additive-probability estimators combined with promises of sparse \emph{output support} can yield sampling~\cite{schwarz2013,pashayan2020}.

\subsection{The optimization analogue: dominating samplers without simulation}\label{sec:repro-opt}
{
{Finally, we ask which stronger forms of classical access to output information can enable us to construct a classical sampler that preserves optimization success, even without approximating the entire output distribution.}
{\color{black} DQI and QAOA also define output distributions $q_x$, so a TV-close classical sampler would reproduce their score statistics. The distinction between predicting a score, finding a good solution, and sampling from the output law is also emphasized in Ref.~\cite{gilfustermcmc2026}.} In particular, TV error smaller than an inverse-polynomial threshold-success probability preserves the ability to find good solutions by repetition. But reproducing the full distribution is more than optimization requires: a classical algorithm may find comparably good solutions without imitating the quantum optimizer's outputs.

We use the $(\kappa,\varepsilon)$-dominating samplers defined in Sec.~\ref{sec:setting-levels}, Eq.~\eqref{eq:event-spoof}.
{\color{black} The strict multiplicative criterion ($\kappa>1$) and TV closeness at small positive error are incomparable in general. Both are covered by Eq.~\eqref{eq:event-spoof}. For example, if $q_x$ is uniform over even-parity strings and $r_x$ is uniform over all strings, then $r_x$ is a $2$-dominating sampler although $\TV(q_x,r_x)=1/2$. The hidden-parity statistical-query example of Sec.~\ref{sec:repro-sq} is therefore easy to dominate in this sense. More generally, a bound $q_x(z)\le\kappa(n)2^{-n}$ certifies that the uniform sampler is a $\kappa$-dominating sampler. This is additional information, not a consequence of the global score moments calculated for DQI or QAOA. Conversely, a TV-close law may assign zero probability to some rare quantum outputs, violating strict domination. The generalized criterion only needs to retain the success probabilities relevant to efficient optimization; it does not demand reproduction of the full output law.}

{\color{black} There is a perhaps more interesting connection to the generative benchmarks here. Suppose $c=2^n C(q_x)$ is polynomially bounded (as in the collision-based anticoncentration regime discussed in Sec.~\ref{sec:repro-circuit}). Let $U_n$ be the uniform law. By Cauchy--Schwarz,
\[
 q_x(E)\le\sqrt{|E|\sum_z q_x(z)^2}=\sqrt{c\,U_n(E)},
 \qquad U_n(E)\ge\frac{q_x(E)^2}{c}.
\]
So in this case even uniformly random classical outputs suffice to find a good solution in polynomial time whenever the quantum algorithm does (provided, of course, that we can recognize a good solution efficiently). In terms of Eq.~\eqref{eq:event-spoof}, $\sqrt{c\,U_n(E)}\le\kappa U_n(E)+c/(4\kappa)$ for every $\kappa\ge1$. Thus uniform sampling is a $(\kappa,c/(4\kappa))$-dominating sampler, with inverse-polynomial slack obtainable by taking $\kappa$ sufficiently large but still polynomial. This does not require TV-close reproduction and does not by itself rule out a polynomial or practical quantum advantage. One catch is that Proposition~\ref{prop:collision} does not in general let us certify the assumption: the collision probability in question can be exponentially small, below the resolution of our additive estimates.}

{
\emph{A route using partial conditional information.} Consider stronger \emph{conditional output statistics}, rather than application-specific scores: for each feasible prefix $u$, suppose we can classically obtain the next-bit probabilities $q_x(Z_i=b\mid Z_{<i}=u)$, but only for the first $m=n-k$ bits, where $k=O(\log n)$. Sample these first $m$ bits using the conditionals and fill the final $k$ bits uniformly. Writing the resulting distribution as $r_x$ and a complete string as $(u,v)$, with $|v|=k$, gives
\begin{equation}\label{eq:partial-conditioning}
 r_x(u,v)=2^{-k}q_x(u)\ge 2^{-k}q_x(u,v),
 \qquad q_x(E)\le 2^k r_x(E)\quad\text{for every }E.
\end{equation}
{\color{black} Thus exact partial conditional access constructs a $(2^k,0)$-dominating sampler, even though it need not allow TV sampling. For example, if the last $k$ bits are always zero, the constructed sampler has $\TV(q_x,r_x)=1-2^{-k}$. More importantly, additive conditional estimates to accuracy $\varepsilon/m$ suffice for a $(2^k,\varepsilon)$-dominating sampler: they produce a prefix distribution within $\varepsilon$ TV of the true marginal, and the uniform suffix then gives
\[
 q_x(E)\le 2^k r_x(E)+\varepsilon\qquad\text{for every }E.
\]
The proof is in Appendix~\ref{app:opt}. Strict multiplicative domination can still be obtained from relative-error conditionals, as described there. This is a modest saving in conditional access (only $O(\log n)$ bits), intended to illustrate the distinction rather than provide a new simulation algorithm. We do not claim that DQI or QAOA supplies these conditionals.} The constructions are stated for bit strings; they extend to outputs over a larger finite alphabet, as in OPI, with the uniform reference distribution and the cost of enumerating suffixes adapted accordingly.

For a \emph{specified} efficiently evaluable optimization objective, the same prefix access gives a stronger task-dependent construction: after sampling $u$ on the first $n-k$ bits, enumerate the $2^k=\poly(n)$ possible suffixes and choose $v^*(u)\in\arg\max_v f_x(u,v)$. With exact prefix sampling, for every threshold $t$,
\[
\Pr_{u\sim q_x^{\le n-k}}[f_x(u,v^*(u))\ge t]\ge\Pr_{z\sim q_x}[f_x(z)\ge t].
\]
This preserves or improves all threshold-success probabilities for that objective, but unlike the uniform-suffix construction it does not preserve arbitrary events independently of the objective. If the generated prefix law is within $\varepsilon$ TV of the true prefix marginal, the same guarantee holds up to additive $\varepsilon$. This does not give an efficient classical DQI optimizer unless the required prefix distribution can itself be sampled efficiently.
}

{The methods in Sec.~\ref{sec:bench-opt} estimate global DQI and QAOA performance statistics; they do not establish efficient access to the prefix conditionals required by this construction. For DQI, the obstruction to obtaining a threshold decision oracle on restricted instances is examined in Ref.~\cite{gilfustermcmc2026}; see also Appendix~\ref{app:opt}. Even a complete score histogram need not reveal which strings attain the scores: ideal DQI histograms count outputs by quality, while related oracle problems separate predictable success scores from classical witness finding~\cite{yamakawa2022}. For a \emph{specified} objective, conditional expected-score access instead gives a task-dependent way to construct good solutions (Appendix~\ref{app:opt}); this need not satisfy the objective-independent event condition~\eqref{eq:event-spoof}. We do not attempt to characterize either form of reproduction for DQI or QAOA.}

Finally, sampling-hardness results for particular QAOA families~\cite{farhiharrow2016,abolins2026} concern the stronger task of reproducing output distributions; they do not establish hardness of finding comparably good solutions, and some such constructions have trivially optimizable cost functions. In this note we do not claim that the accessible DQI or QAOA benchmarks construct dominating samplers.
}

\section{Discussion and outlook}
Intuitively, benchmarking a quantum algorithm classically in every respect would amount to replacing it classically. Yet several candidates for quantum advantage allow properties of their outputs to be computed classically, and from these one obtains benchmarks: application scores and diversity measures for generators, success guarantees for optimizers. This note asked how far such benchmarking can go before it turns into a classical replacement.

The answer depends on what one accepts as a replacement. We deliberately worked with strong notions of classical reproduction: for generative models, a classical sampler close to the trained model in total variation, which preserves every bounded test; for optimization, a classical algorithm that finds comparably good solutions. For weaker notions, such as matching only the announced benchmarks, the picture can differ~\cite{kurkinmoltenidunjko2026}. With respect to the strong notions, our findings place the boundary in the kind of information accessed, not in the number or variety of benchmarks. The benchmarks above are computed from global expectation values at additive precision. Such information, even for arbitrary bounded tests chosen adaptively, does not fix the output distribution. What crosses the boundary is finer information: conditional probabilities, or moments together with a known small Fourier support, give a classical sampler, and for optimization, conditionals for all but logarithmically many bits already preserve the ability to find good solutions. These are limits on kinds of classical access, not on the benchmark values themselves, which might be computable in other ways. We therefore know of no general reason why useful classical benchmarking and quantum advantage should be incompatible. In one oracle setting they provably coexist~\cite{kramer2026}, and under the sampling-hardness assumptions for IQP circuits or boson sampling, with the total-variation criterion, they are compatible as well~\cite{kurkinmoltenidunjko2026}, although there the quality of the benchmarks and their spoofability call for further analysis.

This leaves a space worth exploring: models whose benchmarks say more about what we actually care about, and whose advantage rests on firmer ground than is known today. Several directions seem natural. One is other kinds of access: quantities beyond expectation values of diagonal observables, such as individual output probabilities, can sometimes be computed, and how to turn them into benchmarks is open. Another is other model families, in which accessible quantities and hardness may be balanced differently than in IQP circuits. A third is the benchmarks themselves: which application-relevant scores admit accurate classical estimates at useful finite sizes, and how closely they track the gold standard. One may also give up guarantees and predict properties of circuits heuristically, for instance with neural networks trained on instances that can still be simulated. Finally, more limited quantum computers can serve as a tool: shallow causal cones can sometimes be run on smaller hardware to estimate ideal large-circuit statistics, even when sampling the complete output requires far more qubits. Related questions arise in supervised learning. We hope that looking for such accessible information, while keeping its operational meaning and limits explicit, will help in evaluating candidate algorithms before they can be executed at their intended scale.

\section*{Acknowledgements}
I thank Joseph Bowles for the discussion on moment matching which inspired me to think about various aspects of the problems mentioned in this note, and for comments on the note. I thank Hao Wang for numerous discussions and in particular for feedback on decision tree benchmarks, and on the coverage aspects. Big props to Elies Gil-Fuster for sanity checks and overall constructive criticism, especially with respect to DQI aspects, and definitions of dequantization. I thank Riccardo Molteni, Andrii Kurkin, Kevin Shen and Adri\'{a}n P\'{e}rez-Salinas for discussions which inspired many of the ideas in this note.

\section*{Disclaimer on AI use}

I used AI (OpenAI and Anthropic, mostly Astra 6, Opus 5.5, Fable 5.1 and more recently some 5.2) extensively in preparing this manuscript, but of course any mistakes, misattributions etc. are mine. Any annoyance in writing style is also fairly directed my way. 
It is also sometimes interesting to spell out what AI did.
Outline, structure of the note, to the level of paragraph headings, bullet-points, and outlines of what is to be said where, sketches of most theorem statements, and most proof sketches are mine. I did not provide detailed LaTeX code of most theorems and proofs but rather talked to AI until the theorem looked how I wanted it (at least morally). Many of my original notes focused on generative modelling, with little mention of how all this looks in the DQI case or, rather, for (combinatorial) optimization tasks. So, in broad strokes, AI had more input there. Let me be boringly precise:
Criterion for optimization from page 8; I started by proposing a $1/poly$ threshold version, AI proposed a more general structure which I kept.
Proposition 1: I gave it the theorem statement in pretty much full detail. I didn't feel like putting the proof as it directly follows from earlier works up to perhaps one triangle inequality or so, AI agreed. I gave it the idea for Proposition 2 and the proof sketch for log depth, then we `discussed' how to easily get a Monte-Carlo version for the poly depth version. AI wrote the short summary of the proof. The idea that it can easily be spoofed: I asked it if it could, it found the construction.  The spoofing question was also asked by other colleagues (Wang and Shen) who commented on the notes. Although this is a tangent, I repeat that the spoofability here it is not an issue for the main points of this paper as explained in Section 2.3.  Lemma 1: I suggested polynomial activation neural nets as an example - the example is I think obvious as these are polynomials which compose by design. AI stated the theorem and worked out the proof. Hardness of spoofing here was rather clear as moments look like constraints, and we search for an optimizing string; AI formalized the proof. Proposition 3: I asked AI to analyse what `diversification' benchmarks we can get beyond collision probability which was rather obvious. AI formulated the proposition and gave the proof. It also proposed mentioning kernel similarity. 
I wanted to use the results of Bravyi, Gosset and Movassagh on quantum mean values as a possible model with good properties, AI wrote the details. I provided the short argument for sampling hardness and then asked it to find this in the literature as *someone* must have stated this somewhere. Same for dynamical Lie algebra arguments
Moving to Section 3.3: in general, my understanding of what DQI does and how the semi-circle law comes about was rather superficial from my memory of Stephen's excellent talks, so I used AI quite a bit to get more details quickly. Further, AI proposed to give more details which involve folded-OPI results that I was not familiar with. Proposition 4: I used AI to push beyond direct mean calculations. AI gave the proposition and proof. 
In Section 4.2 I wanted to see what happens when the computable quality function is not sparse. I had the idea we could access this by connecting to SQ learning (thanks to Mina Doosti for inspiring me to think about SQ more), to show that even that is not enough (if expectations are given to additive error).  AI came up with the construction and found ref \cite{hinsche2021}.
For Section 3.3, the conditional access was rather obvious (also not practically reasonable) and my suggestion. AI worked out the results. Proposition 5 is entirely AI. I just asked it if we can do better. It gave me Proposition 5. It is correct; I am not sure how important it is yet but left it in as it may end up being. Clifford example in Section 4.4 I am also uneasy to report AI found. I knew what I roughly wanted but had no starting idea for the construction. In hindsight I had been prompting it about SQ before, so maybe this led the approach for AI. Section 4.5 is shorter and weaker than I would have hoped, but it is what I have. It highlights that in some cases indeed we can get ``gold-standard dequantization'' for DQI-type optimization approaches (in the sense of outputting a distribution) which do not suffice for TVD spoofing but do for the relevant criterion for optimization. The approach to see if weakening conditional access sufficient for TVD was a clear thing to try, and I asked AI to work it out, and it did. I cannot not be impressed.

\appendix
\section{Technical observations and qualifications}
\subsection{Fourier scores, tree predictors, and finite training loss}\label{app:fourier}
Let $\widetilde g(z)=\sum_{s\in S}c_s\chi_s(z)$ and $L=\sum_{s\in S}|c_s|$. Estimating each $\widehat q(s)$ to $\eta/L$ (for $L>0$) gives an overall expectation error at most $\eta$, and the approximation error is bounded by $\E_q|g-\widetilde g|\le\|g-\widetilde g\|_\infty$. {\color{black} For randomized moment estimates, amplify their confidence and take a union bound over the polynomially many requested terms. The $L=0$ case is immediate. This proves Proposition~\ref{prop:benchmark}.} Explicit polynomial support is sufficient but not essential: if one can efficiently sample $s$ with probability $|c_s|/L$, evaluate the sampled coefficient, and use a bounded unbiased moment estimator, then sampling these terms gives an estimator of the same expectation with $O(L^2/\eta^2)$ draws, even for exponentially many nonzero coefficients. More concretely, {\color{black} consider a decision tree with $\ell$ leaves and values} $a_\lambda\in[-1,1]$. For each feasible root-to-leaf path let $P_\lambda$ be the set of distinct tested variables and let $b_{\lambda i}\in\{\pm1\}$ be their specified values. We may assume without loss of generality that no variable is tested twice on a path: repeated tests are either redundant or lead to impossible branches, which can be pruned. The path indicator $J_\lambda$ and score are
\[
 J_\lambda(x)=2^{-|P_\lambda|}\sum_{S\subseteq P_\lambda}
      \left(\prod_{i\in S}b_{\lambda i}\right)\chi_S(x),
 \qquad {\color{black} g(x)=\sum_{\lambda=1}^{\ell}a_\lambda J_\lambda(x).}
\]
{\color{black} Thus $\|\widehat g\|_1\le\sum_\lambda|a_\lambda|\le\ell$ (cf.~\cite{kushilevitz1993}).} Set $A=\sum_\lambda|a_\lambda|$. {\color{black} If $A=0$, return zero.} To estimate $\E_qg$ without enumerating its Fourier terms, sample a leaf $\lambda$ with probability $|a_\lambda|/A$, then independently include each input bit tested on that path in $S$ with probability $1/2$. Multiply a bounded unbiased estimator $M_S\in[-1,1]$ of $\widehat q(S)$ by $A\operatorname{sgn}(a_\lambda)\prod_{i\in S}b_{\lambda i}$. Its expectation is $\E_qg$, its magnitude is at most $A$, and $O(A^2\eta^{-2}\log(1/\delta))$ independent trials give additive accuracy $\eta$ with failure probability $\delta$. In particular, a polynomial-leaf tree is benchmarkable even at depth $n$; the explicit Fourier expansion may contain exponentially many terms. {\color{black} The bounded unbiased parity estimators used in the IQP setting provide the required oracle. For an additive-error estimator, use the same random leaf and mask but request accuracy $\eta/(2A)$ on each moment (if $A\le\eta$, zero already suffices). Compare the average to the hypothetical average using exact moments: on the event that all estimates are accurate the difference is at most $\eta/2$. Hoeffding bounds the exact-moment average to accuracy $\eta/2$ using $O(A^2\eta^{-2}\log(1/\delta))$ draws; amplify each oracle call to failure probability at most $\delta/(2T)$, where $T$ is the number of draws, and take a union bound. This yields polynomial time even without unbiasedness. A linear binary score has degree one.}

\paragraph{Proof of Lemma~\ref{lem:poly-network}.} The affine map at each layer preserves polynomial degree, and applying an activation of degree $d$ multiplies the degree by at most $d$. Starting from degree-one inputs therefore yields degree at most $d^L$. On $\{-1,1\}^n$, reduce each monomial using $x_i^2=1$ to obtain the unique multilinear (Fourier) expansion; no Fourier character involves more than $D$ variables, giving the support bound. Direct symbolic composition and multilinear reduction use $n^{O(d^L)}$ arithmetic operations for fixed $L,d$; the rational bit lengths stay polynomial under the stated finite-description assumptions. Because $|g(x)|\le1$, {\color{black} Parseval gives $\sum_S\widehat g(S)^2=\E_{x\sim\mathrm{Unif}}g(x)^2\le1$.} Since at most $M=M(n,D)$ coefficients are nonzero, Cauchy--Schwarz yields the sharper bound $\|\widehat g\|_1\le\sqrt M$, rather than merely $M$. Estimating these $M$ moments to additive accuracy $\eta/\sqrt M$ therefore proves the claim via Proposition~\ref{prop:benchmark}; when bounded unbiased parity estimators and coefficient-weighted Fourier-term sampling are available, the corresponding Monte Carlo trial bound improves from $O(M^2/\eta^2)$ to $O(M/\eta^2)$ (not counting the potentially expensive coefficient enumeration). For example, $L=d=4$ permits $D=256$, so polynomial scaling here may be prohibitive even for moderate $n$. This lemma is only an upper bound; efficient Fourier-term sampling or additional weight structure can improve matters in particular architectures.

{\paragraph{Quadratic-activation scores can be hard to optimize.} For a graph $G=(V,E)$ and $x\in\{-1,1\}^{|V|}$, the normalized MaxCut score can be written $g_G(x)=1-\frac{1}{4|E|}\sum_{(i,j)\in E}(x_i+x_j)^2$. This is a one-hidden-layer network with quadratic activation and one hidden unit per edge, followed by a linear readout. It computes the cut fraction on Boolean inputs, so maximizing such a network score is \textup{N}P-hard, despite its low-degree Fourier representation. This says nothing about the difficulty of merely matching the expected score of a given trained generator.}

\paragraph{Proof of Proposition~\ref{prop:collision}.}
For $\chi_s(z)=(-1)^{s\cdot z}$, Fourier orthogonality gives
\[
\E_{s\sim\mathrm{Unif}}[\chi_s(z)\chi_s(z')]=\mathbf1[z=z'].
\]
Applying this to two independent $q$-samples yields Eq.~\eqref{eq:collision}. To estimate it additively, draw a uniform mask $s$ and use two \emph{independent} bounded unbiased estimates $M_s,M'_s\in[-1,1]$ of $\widehat q(s)$. The product $M_sM'_s$ has expectation $C(q)$ and absolute value at most one, so $O(\varepsilon^{-2}\log(1/\delta))$ trials suffice for error $\varepsilon$ with failure probability $\delta$. Under the proposition's weaker assumption of polynomial-time additive estimates rather than bounded unbiased estimates, estimate each requested $\widehat q(s)$ to $O(\varepsilon)$ accuracy and average its clipped square over $O(\varepsilon^{-2}\log(1/\delta))$ independently chosen masks; the total cost remains polynomial.

For $\mu=\E_qg>0$, use $q_g(z)=q(z)g(z)/\mu$ in the same identity. The shifted score moment is
\[
 a_s=\E_q[g(Z)\chi_s(Z)]
      =\sum_t\widehat g(t)\widehat q(s\oplus t).
\]
If $\widehat g$ is given explicitly with polynomial support and controlled $\ell_1$ norm, each $a_s$ has an additive polynomial-time estimator by the same parity procedure as Proposition~\ref{prop:benchmark}. A signed Fourier-term estimator with coefficient mass $A=\poly(n)$ also works: sample one Fourier term $t$ from the score, but request the \emph{shifted} parity $s\oplus t$, obtaining an unbiased estimator of $a_s$ of magnitude at most $A$. In particular, for a polynomial-leaf tree, sample its signed root-to-leaf Fourier terms exactly as above, with the shifted mask; no full expansion is required. Two independent shifted estimators yield an unbiased estimate of $a_s^2$ bounded by $A^2$. {\color{black} If only additive parity estimates are available, first estimate each $a_s$ using the additive-error version of the signed-term procedure above, then average the clipped squares over uniform masks, with confidence amplification as needed.} Averaging over uniform masks gives the numerator of Eq.~\eqref{eq:weightedcollision} to inverse-polynomial additive accuracy in polynomial time. Estimating $\mu$ separately and dividing by $\mu^2$ requires polynomially stronger additive precision when $\mu\ge1/\poly(n)$; under this hypothesis the overall cost remains polynomial. It may still have a large variance or poor finite-size constants. If $C(q_g)$ is exponentially small, only additive, not relative, accuracy is ensured.

The pairwise Hamming identity follows from $\Pr[Z_i\ne Z'_i]=(1-\E\chi_{e_i}(Z)\,\E\chi_{e_i}(Z'))/2$. More general two-output kernels $k(z,z')=\sum_{s,t}c_{st}\chi_s(z)\chi_t(z')$ are accessible whenever their coefficient representation has polynomial estimation cost, since their expectation is $\sum_{s,t}c_{st}\widehat q(s)\widehat q(t)$. For any fixed integer $r\ge2$, a further application of Fourier orthogonality yields
\[
 \Pr[Z_1=\cdots=Z_r]
 =\E_{s_1,\ldots,s_{r-1}\sim\mathrm{Unif}}
 \left[\prod_{j=1}^{r-1}\widehat q(s_j)\,\widehat q\bigl(s_1\oplus\cdots\oplus s_{r-1}\bigr)\right],
\]
which likewise has an additive polynomial-time estimator for fixed $r$. This counts collisions of output encodings; identifying molecules or chemical scaffolds requires extra structure.

For a training kernel $k$, if $g$ belongs to its reproducing-kernel Hilbert space $\mathcal H_k$, then $|\E_qg-\E_pg|\le\|g\|_{\mathcal H_k}\operatorname{MMD}_k(q,p)$ by Cauchy--Schwarz of mean embeddings~\cite{gretton2012}. A score sensitive to high-order properties can have very large $\|g\|_{\mathcal H_k}$, so at finite MMD this bound may be vacuous; inductive bias may nevertheless make the score useful. This is a qualification about loss versus benchmark, not a criterion for classical reproduction.

\subsection{Additive Fourier errors and total variation}\label{app:tv}
Write $N=2^n$. Fourier inversion gives $q(z)=N^{-1}\sum_s\widehat q(s)\chi_s(z)$. If coefficient errors are $e_s$, with $e_0=0$ and $|e_s|\le\delta$, then Cauchy--Schwarz followed by Parseval yields
\[
 \frac12\sum_z\left|N^{-1}\sum_se_s\chi_s(z)\right|\le\frac12\sqrt{\sum_s e_s^2}\le\frac{\sqrt{N-1}}2\delta.
\]
The reconstructed function may be signed. Euclidean projection onto the probability simplex does not increase its distance from $q$ in $\ell_2$, and gives the same order of TV guarantee. Conversely, an empirical distribution supported on $t=O(n/\delta^2)$ uniform random strings has, with positive probability, all nonzero parity moments at most $\delta$ in magnitude, yet is at TV distance at least $1-t/2^n$ from the uniform law. {\color{black} This is the standard small-bias phenomenon~\cite{naornaor1993}. In particular, take $t=2^{\lfloor n/2\rfloor}$ independent uniform strings (allowing repetitions). Hoeffding and a union bound over the $2^n-1$ masks give a realization with every nontrivial moment $O(\sqrt{n/t})$, while the support has size at most $t$. This single sequence defeats every inverse-polynomial tolerance asymptotically.}

If answers to \emph{every} bounded test in $[0,1]$ agreed within $\delta$, the variational formula would instead imply TV distance at most $\delta$. Restricting to efficiently computed tests does not in general furnish the optimal TV discriminator, and the number and precision of available queries matter. A strong \emph{relative} guarantee on every signed moment would give a different conclusion: if $|e_s|\le\varepsilon|\widehat q(s)|$ for every $s\ne0$, then $\TV(q,\widetilde q)\le\frac\varepsilon2\sqrt{2^n\sum_zq(z)^2-1}$ for the inverse Fourier reconstruction (and a bound of the same order after projection). This is $O(\varepsilon)$ for distributions with bounded collision-density ratio $2^n\sum_zq(z)^2$. {\color{black} Such relative accuracy is demanding, including the requirement of exact zero estimates for zero-valued moments.} Exponentially accurate \emph{additive} estimates of all moments, used with exponential-time Fourier inversion, suffice information-theoretically.

\subsection{Adaptive statistical-query access and exponential precision}\label{app:sq}
For a hidden $s\in\F_2^n$ let $q_s(x,y)=2^{-n}\mathbf1[y=s\cdot x]$. Write a bounded query $g(x,y)\in[0,1]$ as $a(x)+(-1)^y b(x)$, where $a=(g(x,0)+g(x,1))/2$ and $b=(g(x,0)-g(x,1))/2$. Then $\E_{q_s}g=\E_{U_n}a+\widehat b(s)$, and Parseval gives $\sum_s\widehat b(s)^2\le1/4$. A statistical-query oracle of tolerance $\tau$ can return $\E_{U_n}a$ for all but at most $1/(4\tau^2)$ secrets at each query. For polynomially many adaptive queries with inverse-polynomial $\tau$, a common transcript remains consistent with exponentially many secrets. Since distinct hidden-parity laws have TV distance $1/2$, no single sampler determined by that transcript can approximate two distinct compatible laws to TV distance strictly below $1/4$. {\color{black} The same argument applies to randomized procedures. For each seed, at most $T/(4\tau^2)$ secrets encounter an invalid common-transcript answer in $T$ queries. Use an oracle that returns the common answer whenever valid and otherwise a valid secret-dependent answer. Coupling each run to the common-transcript run with the same seed shows that the average over secrets of the TV distances from their output laws to a single secret-independent output law is at most $T/(4\tau^2 2^n)$. By Markov and the pairwise TV separation, for any fixed target error below $1/4$ only a vanishing fraction of secrets can be approximated to that error with polynomial query budget and inverse-polynomial tolerance.} This is the standard statistical-query obstruction~\cite{kearns1998}; it actually holds even for unrestricted bounded queries, so assuming that $g$ is efficiently computable is not used in the information-theoretic lower bound. It is about polynomially many oracle answers, not computational cost of postprocessing or fully described circuits.

Exponential precision changes this example. For each coordinate $i$, let $b_i(x)=(-1)^{x_i}\mathbf1[x_j=0\text{ for all }j\ne i]$, with $|b_i|\le1$, and choose $g_i(x,y)=\frac12+\frac12(-1)^y b_i(x)$. Then $\E_{q_s}g_i=\frac12+2^{-n}s_i$, and the two possible values differ by $2^{-n}$. Thus additive error strictly below $2^{-(n+1)}$ lets us recover the bit $s_i$ by thresholding at $1/2+2^{-(n+1)}$; $n$ such exponentially precise queries reveal $s$. This does not contradict the inverse-polynomial tolerance lower bound; it illustrates why \emph{precision} must be part of any benchmarking claim. Conversely, even \emph{exact point-probability access} alone does not imply efficient black-box sampling: for $q=\delta_w$ with unknown $w\in\{0,1\}^n$, an oracle returning $q(z)$ simply answers whether $z=w$, and a classical sampler requires $\Omega(2^n)$ worst-case queries. This is distinct from access to conditional probabilities of prefixes.

\subsection{Known Fourier support, Clifford IQP and peakedness}\label{app:structure}
For Proposition~\ref{prop:sampler}, let $m=|S|$, and approximate each coefficient to error at most $\eta/m$ with high joint confidence. Put $w(z)=\sum_{s\in S}\widehat q(s)\chi_s(z)=2^nq(z)$ and $\widetilde w(z)=\sum_{s\in S}\widetilde{\widehat q}(s)\chi_s(z)$, so $|w-\widetilde w|\le\eta$. Set $h=\max(0,\widetilde w)$ and $Z=\E_{U_n}h$. Then $\E_{U_n}|h-w|\le\eta$ and $|Z-1|\le\eta$. The bound $h(z)\le\sum_s|\widetilde{\widehat q}(s)|=O(m)$ permits rejection sampling from uniform at expected cost $O(m)$; normalization gives output distribution $r(z)=2^{-n}h(z)/Z$, with $\TV(r,q)=O(\eta)$.

For completeness, let $N$ be odd and $t\in\F_2^N\setminus\{0\}$. An alternating bilinear form on $\F_2^N$ can be chosen with radical $\operatorname{span}\{t\}$; in coordinates it has a symmetric zero-diagonal matrix $A$ of rank $N-1$. Define $Q_A(u)=\sum_{i<j}A_{ij}u_iu_j$ and choose $\ell$ so that $\ell\cdot t=Q_A(t)$. The diagonal Clifford $D|u\rangle=(-1)^{Q_A(u)+\ell\cdot u}|u\rangle$ uses only commuting $CZ$ and $Z$ gates. For $H^{\otimes N}DH^{\otimes N}|0^N\rangle$, expanding the squared Walsh amplitude and summing over the input gives
\[
 \Pr[Z=z]=2^{-N}\sum_{h\in\ker A}(-1)^{Q_A(h)+\ell\cdot h+z\cdot h}
 =2^{-(N-1)}\mathbf1[t\cdot z=0].
\]
Thus the circuit gives the uniform law on $H_t$, for arbitrary nonzero $t$ when $N$ is odd. The kernel of $A$ exposes $t$ and gives an exact classical sampler. With $t=(s,1)$ and even $n=N-1$, it is the hidden-parity law if $s$ is concealed. This is a stabilizer example, not a generic IQP simulation theorem~\cite{aaronsongottesman2004}. A separate notion is a peaked distribution with a large probability assigned to a small number of output strings. Such probability-space concentration can support different sampling and verification strategies; it is not equivalent to sparse Fourier support~\cite{aaronsonzhang2024,kremerdupuis2026}.

\paragraph{\textcolor{black}{Parity access and shallow two-dimensional circuits.}} {There is a complementary complexity-theoretic observation about the 2D constant-depth setting of Sec.~\ref{sec:bench-beyond}: {\color{black} worst-case \emph{exact} classical sampling is hard under standard polynomial-hierarchy assumptions by the argument of Terhal and DiVincenzo~\cite{terhaldivincenzo2004}, which applies already to the depth-three two-dimensional setting discussed by Napp et al.~\cite{napp2022}.} Related earlier two-dimensional sampling-hardness constructions are discussed by Gao, Wang and Duan~\cite{gao2017} and Bermejo-Vega et al.~\cite{bermejovega2018}. Thus efficient additive estimation of all individual parities does not by itself give an efficient exact sampler under these assumptions. This does \emph{not} imply hardness of sampling to constant TV error; indeed, some shallow random 2D circuit ensembles admit efficient approximate classical samplers~\cite{napp2022}. Huang et al.~\cite{huangmcclean2024} also discuss the learning of shallow 2D circuits whose output distributions can be hard to sample classically. None of these statements proves sampling hardness for a particular trained model.}

\subsection{Mean-value estimators and noisy-output sampling}\label{app:meanvalues}
Theorem~1 of Bravyi, Gosset and Movassagh~\cite{bravyigossetmovassagh2021} supplies relative estimates of product-observable expectations with local factors sufficiently close to the identity. For example, for a bitstring output $z$ and sufficiently small $t>0$, this includes the Hamming-weight generating function $\E_q(1+t)^{n-|z|}(1-t)^{|z|}$, or a normalized bounded version. Its ordinary Fourier expansion can have exponentially many terms. Bravyi, Gosset and Movassagh already discuss an independent bit-flip channel immediately before measurement and the availability of relative-error estimates in the very strong-noise regime. {\color{black} Applying their estimate to \emph{all output prefixes} and using sequential conditioning gives a classical sampler for that strongly noised law. We give this reduction as an illustration of relative-error access, and below compare it with a direct sampling argument that works at lower noise.}\par
\begin{proposition}[Strong output noise gives a classical sampler]\label{prop:smoothed}
Let $U$ be a depth-$d$ circuit of two-qubit gates on a product-state input, with light-cone parameters $\ell_1,\ell_4$ as in Ref.~\cite{bravyigossetmovassagh2021}. Fix an absolute $\beta>1$. For $0\le t\le(60\beta\ell_1\ell_4)^{-1}$, the output distribution $q_{(1-t)/2}$ obtained after independent bit flips of probability $(1-t)/2$ admits classical polynomial-time sampling to any prescribed inverse-polynomial total variation error, for fixed $d$.
\end{proposition}

Let $q$ be the computational-basis output of a depth-$d$ two-qubit circuit $U$, and let $q_\eta$ be the law obtained by independently flipping each output bit with probability $\eta=(1-t)/2$. For a prefix $u\in\{0,1\}^k$, direct expansion of the classical bit-flip channel gives
\[
 q_\eta(u)=2^{-k}\langle0^n|U^\dagger\biggl[\bigotimes_{j\le k}\bigl(I+t(-1)^{u_j}Z_j\bigr)\otimes I^{\otimes(n-k)}\biggr]U|0^n\rangle.
\]
Theorem~1 of Bravyi, Gosset and Movassagh~\cite{bravyigossetmovassagh2021} gives a deterministic \emph{relative} approximation to each product expectation under the explicit condition $\|O_j-I\|\le(60\beta\ell_1\ell_4)^{-1}$, with runtime $(n/\rho)^{O(\ell_1)}$ for relative precision $\rho$. For depth-$d$ two-qubit circuits, $\ell_1\le2^d$ and $\ell_4\le2^{4d}$, so the allowed $t$ is of order $2^{-5d}$ \emph{with a small prefactor}, and the polynomial runtime exponent may itself be of order $2^d$. All such expectations are strictly positive for $0\le t<1$, since the local factors are positive definite. Taking the estimator magnitude, if needed, and multiplying by the known factor $2^{-k}$ therefore gives relative estimates of every prefix probability. Given both child probabilities $q_\eta(u0),q_\eta(u1)$ within relative error $\rho$, normalize the two estimates to approximate $q_\eta(z_{k+1}=b\mid u)$ to additive $O(\rho)$. Sequentially generate the $n$ bits with $\rho=O(\varepsilon/n)$; coupling the approximate and exact conditional processes bounds the resulting total variation error by $O(n\rho)\le\varepsilon$. Only polynomially many invocations of the mean-value estimator, at inverse-polynomial relative precision, are used. This proves Proposition~\ref{prop:smoothed}. {\color{black} The result concerns strong output noise, not a TV approximation of the unsmoothed distribution.\par
\emph{An alternative sampling argument.} In fact an elementary percolation argument gives a larger sufficient noise regime (cf. the use of percolation for noisy IQP circuits in Ref.~\cite{rajakumar2025}). Independently retain each ideal output bit with probability $t$, and otherwise replace it by a fresh fair bit. On the graph connecting output bits with overlapping backward cones the maximum degree is at most $D=2^{2d}$: each cone contains at most $2^d$ input wires, each affecting at most $2^d$ outputs. For $t<1/(2eD)$, the probability that a retained connected component has size at least $L$ is at most $nt(eDt)^{L-1}$, by counting rooted connected sets of size $L$ (at most $(eD)^{L-1}$ per root). Thus $L=O(\log(n/\varepsilon))$ suffices to make the failure probability at most $\varepsilon$. Distinct components have disjoint backward cones and hence independent measurement marginals on a product input. Simulate each component's cone, of size at most $2^d L$ input wires, and sample its marginal; on the rare event of a larger component return an arbitrary string. For fixed $d$ this yields TV error $O(\varepsilon)$, allowing for numerical approximation, in time polynomial in $n,1/\varepsilon$ with exponent $O(2^d)$ up to polynomial factors. The sufficient $t$ is now of order $2^{-2d}$, rather than the much smaller sufficient bound in Proposition~\ref{prop:smoothed}. The proposition is therefore an illustration of the general relative-prefix reduction, not the best sampling method in this noise regime.\par}
There is a significant finite-size qualification. Fourier damping under independent output bit flips gives $\widehat q_{(1-t)/2}(s)=t^{|s|}\widehat q(s)$. Parseval and $|\widehat q(s)|\le1$ thus imply
\[
 \TV(q_{(1-t)/2},U_n)\le\frac12\sqrt{(1+t^2)^n-1}
 \simeq\frac t2\sqrt n\quad (nt^2\ll1),
\]
where $U_n$ is the uniform law. Hence even the \emph{uniform sampler}, without using Theorem~1, already gives a small TV error over an enormous finite-size range. For illustration, take $d=2$, $\beta=2$ and the conservative light-cone estimates $\ell_1\le4$, $\ell_4\le256$. Then $t\le1/122880$, and the displayed bound is below $0.041$ at $n=10^8$ (and smaller for fewer bits). Thus the sequential-sampling reduction is mathematically valid but its extra power over trivial sampling appears only at very large sizes, or at particularly demanding target precision; one should not infer practical usefulness from the polynomial-time statement.

\subsection{Optimization benchmarks, conditioned scores and local circuits}\label{app:opt}
{\paragraph{Partial conditioning and dominating samplers.}
{\color{black} For the construction in Eq.~\eqref{eq:partial-conditioning}, exact sequential conditionals produce the correct marginal $q_x(u)$ on the first $m$ bits, while the uniform suffix gives $r_x(u,v)=2^{-k}q_x(u)$. With additive conditional error at most $\varepsilon/m$ (clipping the next-bit probability to $[0,1]$), sequential coupling gives $\TV(q_x^{\le m},\widetilde q_x^{\le m})\le\varepsilon$. At zero-probability prefixes of the true law the estimates can be arbitrary, since coupling only needs accuracy before the two runs diverge. For an event $E$, let $P_E=\{u:\exists v,(u,v)\in E\}$. Then $q_x(E)\le q_x^{\le m}(P_E)\le\widetilde q_x^{\le m}(P_E)+\varepsilon\le 2^k r_x(E)+\varepsilon$, where $r_x$ now uses the approximate prefix and uniform suffix. For the strict multiplicative guarantee, use the following stronger assumption instead.} If the two estimated branch probabilities at each step are within factors $1\pm\alpha$ of their true values, then after normalization the selected branch has probability at least $(1-\alpha)/(1+\alpha)$ times its true conditional probability. Multiplying along the $m$-bit prefix gives $r_x(u,v)\ge 2^{-k}[(1-\alpha)/(1+\alpha)]^m q_x(u,v)$. The same pointwise bound implies the event inequality by summation. In particular $\alpha\le1/(10n)$ adds only a constant factor to the overhead $2^k$. The multiplicative guarantee is an explicit assumption of the estimator, including on rare prefixes; no assertion is made about its availability for the quantum optimizers discussed here.}

\paragraph{Additional performance comparisons.} In the max-XORSAT examples of Ref.~\cite{jordan2025}, DQI outperforms some general-purpose heuristics at matched budgets, while a tailored classical heuristic can do better. The Markov-chain methods of Ref.~\cite{gilfustermcmc2026} match the target quality on studied cases, although their observed OPI scaling remains exponential. These comparisons concern finding good outputs, rather than TV reconstruction of the DQI law, and neither settles the best-of-polynomially-many question.

\paragraph{QAOA sampling is a different problem.} Farhi and Harrow~\cite{farhiharrow2016} described sampling-hard QAOA settings. More recently, particular degree-three, depth-one families were shown hard to sample with multiplicative error $2^{n^s}$ for fixed $s<1$, under polynomial-hierarchy assumptions~\cite{abolins2026}. Their cost functions are trivially optimizable, and these are not the triangle-free MaxCut instances described in Sec.~\ref{sec:bench-opt}; the results do not prove constant-TV hardness or an optimization advantage for that MaxCut example.

For an ideal DQI polynomial-state law $q_x(z)\propto|P(f_x(z))|^2$, its score histogram obeys
\[
 \Pr_{z\sim q_x}[f_x(z)=t]=N_x(t)|P(t)|^2/Z_x,\quad N_x(t)=|\{z:f_x(z)=t\}|.
\]
It is information about the \emph{numbers} of outputs of each score, not their identities. {Marwaha et al.~\cite{marwaha2025} also give efficient evaluation of individual DQI output probabilities and a $\mathrm{BPP}^{\mathrm{NP}}$ sampling procedure, neither of which is a general polynomial-time classical optimizer.} {\color{black} For ideal OPI with equally sized acceptance sets and fixed polynomial $P$ of degree $\ell$, the instance independence of the $j$th DQI score moment whenever $2\ell+j\le n$} is the relevant specialization of the low-order moment identities of Gil-Fuster et al.~\cite[Theorem~3]{gilfustermcmc2026}, using the dual-code distance $d=n+1$. We need only one further conditional observation: fixing $k$ initial coefficients in monomial order leaves a weighted Vandermonde system on the remaining $n-k$ variables. The conditional mean is therefore still independent of the chosen prefix whenever $2\ell+1+k\le n$. This is a sufficient degree-range statement, not a general algorithm for computing prefix-conditioned means.

Neither the low-order moment identities nor this conditional-prefix observation supplies the branch-dependent estimates needed for conditional-expectation derandomization. {\color{black} If one can identify which child prefixes have nonzero probability and estimate the mean score conditioned on each such prefix to accuracy $\eta$, one can choose the feasible branch with the largest estimated mean at each step and find a solution with score at least $\E f-2n\eta$}~\cite{alonspencer2016}.

Ref.~\cite[Appendix~D.2]{gilfustermcmc2026} describes why the usual search-to-decision reduction does not follow from DQI's global performance guarantee: restricting variables can degrade the code distance and the certified score threshold, and the required efficient decoder need not be preserved. A true decision oracle for all restricted problems, or the conditional-score access assumed here, would be stronger information. This observation does not show that efficient classical DQI optimization is impossible.

{\color{black} For a sharper operational target, apply the same conditional-expectation argument directly to the Boolean score $g(z)=\mathbf1[f_x(z)\ge t]$. If $\E_{q_x}g\ge\gamma$ and feasible child prefixes can be identified and their conditional success probabilities estimated to additive accuracy $\eta<\gamma/(2n)$, greedy branching produces a feasible string with $g(z)\ge\gamma-2n\eta>0$, hence $f_x(z)\ge t$. This suffices for finding a good solution without a TV-close sampler. It does not establish access to such probabilities for DQI or QAOA. In the folded-OPI membership-query setting, a uniform efficient procedure producing solutions at thresholds excluded by the classical lower bound would contradict that lower bound~\cite{kramer2026}.}

For QAOA on a bounded-degree interaction graph, Heisenberg propagation of each edge observable through the $p$ cost/mixer layers confines it to the radius-$p$ graph neighborhood. For $F=m^{-1}\sum_e C_e$, expand $F^j=m^{-j}\sum_{e_1,\ldots,e_j}\prod_{a=1}^j C_{e_a}$. There are at most $m^j$ terms, each supported on at most $2j$ output bits, and each has a combined backward cone of size bounded in terms of $p,j$ and the maximum degree, independent of $n$. {\color{black} Direct simulation therefore yields every fixed-order moment to additive accuracy $2^{-b}$ in time polynomial in $n,b$, assuming gate entries can be computed to the requisite precision in polynomial time: the $m^j$ bounded terms each involve only constant-size computations.} This also applies to fixed-order moments of other sums of local scores.

For comparison, boundedness $0\le F\le1$ gives the elementary variance-only inequality $\Pr[F\ge\mu+v/4]\ge v/4$: indeed $Y=F-\mu$ obeys $\E Y_+=\E|Y|/2\ge v/2$, while $\E Y_+\le a+\Pr[Y\ge a]$ for any $a>0$; take $a=v/4$. A dependency graph of bounded degree gives $v\le(\Delta+1)/(4|E|)$, so the improvement of $v/4$ in the \emph{score fraction} is weak. If the actually computed values satisfy $v=\Theta(1/|E|)$ and $K=O(1)$, Eq.~\eqref{eq:qaoatail} instead certifies an excess of order $\sqrt{|E|}$ cut edges above the mean with constant probability. These assumptions are not automatic.\par
For the fourth-moment bounds, put $Y=F-\mu$, $\sigma^2=\E Y^2=v>0$ and $K=\E Y^4/v^2$. By H\"older interpolation,
\[
  \sigma^2=\E|Y|^2\le(\E|Y|)^{2/3}(\E|Y|^4)^{1/3},
  \quad\text{hence}\quad\E|Y|\ge\frac{\sigma}{\sqrt K}.
\]
Since $\E Y=0$, $\E(Y)_+=\E|Y|/2\ge\sigma/(2\sqrt K)$. Cauchy--Schwarz gives $\E(Y)_+\le\sigma\sqrt{\Pr(Y>0)}$, and thus $\Pr(Y>0)\ge1/(4K)$. For any $a>0$ we also have $\E(Y)_+\le a+\sigma\sqrt{\Pr(Y\ge a)}$. Choosing $a=\sigma/(4\sqrt K)$ proves the second inequality in Eq.~\eqref{eq:qaoatail}. {\color{black} These bounds require no asymptotic limit. Numerical certification can use exponentially small additive errors at polynomial cost under the precision assumption above; resolving a variance smaller than the available precision still requires care.} For bounded local terms on a product input, define the dependency graph by overlap of backward causal cones and let its maximum degree be $\Delta$. Since $\operatorname{Var}(C_e)\le1/4$ and $|\operatorname{Cov}(C_e,C_f)|\le1/4$, at most $|E|(\Delta+1)$ ordered pairs contribute, so $v\le(\Delta+1)/(4|E|)$. {\color{black} The one-sided dependency-graph inequality~\cite{janson2004} gives $\Pr[F-\mu\ge a]\le\exp[-2|E|a^2/(\Delta+1)]$ and the same bound for the lower tail. In particular, $T_{A,\gamma}(x)\le\mu+\sqrt{(\Delta+1)\log(1/\gamma)/(2|E|)}$. For $\gamma\le1/2$ the lower tail also gives $T_{A,\gamma}(x)\ge\mu-\sqrt{(\Delta+1)\log 2/(2|E|)}$. At fixed depth and degree, the attainable threshold at inverse-polynomial success probability is therefore already determined by the mean up to $O(\sqrt{\log n/|E|})$. The fourth-moment lower bound above can certify an improvement on the natural fluctuation scale, rather than a parametrically larger gain.} These calculations concern the ideal circuit, not full-device noise.

\subsection{Spoofing and task-dependent reproduction}\label{app:scope}
{
\paragraph{Generative models: two distinct readings of a benchmark.}
\emph{(i) The application goal is not completely specified.} Consider molecular discovery. We may train a generator using one loss and evaluate it with predicted toxicity, synthesizability, novelty or diversity. But even a carefully chosen collection of numerical tests is not necessarily the full goal: other requirements may emerge, and good scores can sometimes be achieved by exploiting the tests rather than learning useful chemistry. This is a standard difficulty of generative modeling, quantum or classical. It motivates using evaluation benchmarks that differ from the training objective, but we should not confuse passing those benchmarks with solving drug discovery. In particular, we do \emph{not} assume that quantum models possess a useful inductive bias. That is a separate claim requiring evidence. If a specific trained quantum distribution \emph{does} have useful properties beyond those tests, then approximating that distribution in TV preserves those properties as well. This is why we study TV-close sampling: it is a strong, task-agnostic sufficient condition for replacing a fixed generator, not a claim that every TV-distant classical model is worse or that the quantum model has useful properties in the first place.

There is also a precise reason this criterion protects tests we have not written down. If $\TV(p,q)\le\epsilon$, any score $g\in[0,1]$ satisfies $|\E_pg-\E_qg|\le\epsilon$. For a downstream procedure using $k$ independent output samples, $\TV(p^{\otimes k},q^{\otimes k})\le k\epsilon$, and classical postprocessing cannot increase this distance. These guarantees concern the \emph{outputs of the fixed trained model}; they do not compare training costs or other resources, and TV closeness need not be necessary to obtain the same application value.

\emph{(ii) The specified benchmarks are the goal.} Here we can ask a different, well-defined question: can a classical strategy match or beat the actual quantum model on those benchmarks? {There are two distinct computational questions. {\color{black} \emph{Benchmark optimization} asks for the best attainable benchmark values without reference to the particular quantum model.}} For a single score $g$ with unrestricted output strings, this reduces to finding $\max_z g(z)$ and outputting a maximizing string. That is easy for a polynomial-size decision tree: take a consistent root-to-leaf path with maximum score. It can be much harder with other scores, constraints or families of benchmarks. {{\color{black} \emph{Model-informed benchmark spoofing} instead asks only to match or beat the particular trained quantum model on those scores, using its description or accessible properties rather than aiming for the mathematical optimum.}} This may be easier, and it can exploit any structure or inductive bias that helps the quantum model \emph{on the announced benchmarks}. It says nothing by itself about desirable properties that those benchmarks omit. The different complexity questions in these two benchmark-level competitions, including for IQP generators, are the subject of companion work. We do not use spoofing as the notion of reproduction in the present note.

\paragraph{Optimization: constructing solutions, not matching distributions.}
For ordinary optimization the value of a proposed solution is specified by the objective $f_x(z)$. What remains nonconstructive is the \emph{algorithm-level} performance information: a classically computable mean, score moments or average over instances may not identify a solution achieving the predicted quality. A classical replacement should produce comparably good solutions at comparable cost, regardless of whether its distribution resembles that of the quantum optimizer. {For randomized optimizers, the dominating-sampler condition of Sec.~\ref{sec:setting-levels} is one objective-independent sufficient guarantee, not a necessary definition of replacement.} For a randomized optimizer, the relevant quantity may be the total probability of crossing a quality threshold within a given execution budget; for a deterministic algorithm, the distinction between knowing output quality and finding the output still applies. Conditional expected-score information is one sufficient way to turn some guarantees into solutions, not a necessary one (Sec.~\ref{sec:repro-opt} and Appendix~\ref{app:opt}).
}

\subsection{A caution on extrapolation}\label{app:extrapolation}
Without structural assumptions, data restricted to a fixed size cutoff cannot guarantee a unique extrapolation: two uniform algorithm families can agree below the cutoff and differ above it. This is a black-box observation, not an objection to extrapolation supported by physical structure or scaling laws. Likewise, increasing the bond dimension of a matrix-product-state surrogate gives no general certificate that it continues to track the full circuit without additional assumptions or error control.

\end{document}